\documentclass[aps,prd,reprint,twocolumn,letterpaper,superscriptaddress,nofootinbib,nobibnotes,longbibliography]{revtex4-2}
\usepackage[T1]{fontenc}
\usepackage{amsmath,graphicx,booktabs,array}
\usepackage{newtxtext,newtxmath}
\usepackage[cal=cm]{mathalpha}
\usepackage{bm}
\usepackage{placeins}
\usepackage[colorlinks=true,linkcolor=blue,citecolor=blue,urlcolor=blue]{hyperref}
\usepackage{bookmark}
\bookmarksetup{addtohook={\ifnum\csname bookmark@level\endcsname=1\relax\bookmarksetup{startatroot}\fi}}
\newcommand{\dd}{\mathrm{d}}
\newcommand{\as}{\mathrm{arcsec}}
\newcommand{\Msun}{M_\odot}
\newcommand{\ind}{\mathbf{1}}
\newcommand{\avg}[1]{\langle #1\rangle_w}
\newcommand{\Avg}[1]{\left\langle #1\right\rangle_w}
\newcommand{\Pe}{\operatorname{Pe}}

\newcommand{\sgn}{\operatorname{sgn}}

\renewcommand{\Re}{\operatorname{Re}}

\newcommand{\rrec}{\rho_{\rm rec}}
\newcommand{\rres}{\rho_{\rm res}}
\newcommand{\rtrial}{\rho_{\rm trial}}
\newcommand{\vlam}{\bm{\lambda}}
\newcommand{\hC}{\bm{h}_C}
\newcommand{\hP}{\bm{h}_P}
\newcommand{\vq}{\bm{q}}
\newcommand{\qhat}{\widehat{\bm{q}}}
\hypersetup{
pdftitle={Caustic magnification and the identification of gravitational-wave lensing},
pdfauthor={Yu Shi, Sheng Long, Jiliang Jing},
pdfsubject={Caustic diffraction, multiple-image interference, and the identification of lensing in millihertz gravitational waves},
pdfkeywords={gravitational-wave lensing, cusp diffraction, companion images, Abell 2744, LISA}}
\graphicspath{{./}}
\begin{document}
\title{Caustic magnification and the identification of gravitational-wave lensing}
\author{Yu Shi}
\email{shiyu@hhtc.edu.cn}
\affiliation{Department of Physics, Huaihua University, Huaihua, Hunan 418008, China}
\author{Sheng Long}
\email[Corresponding author.\ ]{shenglong@ucas.ac.cn}
\affiliation{School of Fundamental Physics and Mathematical Sciences, Hangzhou Institute for Advanced Study, University of Chinese Academy of Sciences, Hangzhou 310024, China}
\author{Jiliang Jing}
\email[Corresponding author.\ ]{jljing@hunnu.edu.cn}
\affiliation{Department of Physics, Key Laboratory of Low Dimensional Quantum Structures and Quantum Control of Ministry of Education, and Synergetic Innovation Center for Quantum Effects and Applications, Hunan Normal University, Changsha, Hunan 410081, China}
\affiliation{Center for Gravitation and Cosmology, College of Physical Science and Technology, Yangzhou University, Yangzhou 225009, China}
\begin{abstract}
Gravitational-wave lensing by galaxy clusters can lift distant
millihertz binaries above threshold, yet strong magnification
does not guarantee that lensing can be recognized in the
waveform. We examine how well local caustic theory predicts
both detectability and lensing identification. Near ordinary
cusps, we show that the same reduced fourth derivative of the
Fermat potential controls cusp formation and physical
diffraction widths. In a fold perturbed by a Gaussian random
potential at fixed tidal variance, this coupling causes higher
detection thresholds to select larger scales that produce fewer
but brighter cusps. Tests in a reconstructed cluster lens
indicate that the quartic approximation predicts the total
local recovery area far more accurately than it predicts which
individual sources cross threshold. In a four-year LISA
simulation near one cusp, we find that a bright triplet makes a
distant binary detectable across a continuous source region,
while its short delays mask lensing over the narrow inspiral
band. Adding a fourth image outside the triplet exposes lensing
across that region at fixed signal-to-noise ratio for any
constant phase offset. At the central source and physical
phase, it also markedly raises the fraction of noisy trials
exceeding a fixed Bayesian evidence threshold. Our analysis
further reveals that destructive
interference after unlensed fitting allows a weak companion to
lower the minimum residual initially, yet we prove that every
threshold across a finite range still admits a unique critical
amplitude. These results show that detecting a distant binary
and recognizing its lensing can probe matter in different
regions of the lens.
\end{abstract}
\maketitle
\raggedbottom

\section{Introduction}
\label{sec:introduction}

Ground-based observations of compact binary coalescences by the
LIGO--Virgo--KAGRA network have ushered in the era of gravitational-wave
astronomy and built a steadily growing catalog of binaries
\cite{Abbott2016GW150914,GWTC3_2023}. Looking ahead, space-based
observatories such as the Laser Interferometer Space Antenna (LISA)
\cite{Colpi2024LISA,Robson2019}, TianQin \cite{Luo2016TianQin}, and
Taiji \cite{Hu2017Taiji} will open the millihertz band, allowing us to
follow binary inspirals for years and observe both massive black hole
binaries out to high redshift and the slowly chirping inspirals of
heavy stellar-mass black hole binaries. With these observations we can explore
the origins of massive black holes and their coevolution with galaxies,
trace the expansion history of the Universe, and test gravity in the
strong-field regime. As gravitational waves from these distant sources
travel across cosmological distances, lensing by intervening galaxies
and galaxy clusters becomes increasingly important
\cite{Oguri2019Review,LiaoBiesiadaZhu2022,LeungWaveOptics2025}. Such
lensing can lift faint binaries above the detection threshold,
while multiple images and diffraction features offer new ways to probe
cluster mass distributions, dark matter substructure, and
gravitational-wave propagation. Yet the very magnification that brings
a distant binary into view may be hard to recognize in its waveform
\cite{Oguri2018,Bondarescu2023}. Mistaking a strongly magnified binary
for a nearer, unlensed one leads us to underestimate its luminosity
distance and biases the inferred redshift and mass distributions
\cite{Oguri2018,Mishra2024}. Even mild waveform distortions can
introduce systematic errors into tests of general relativity
\cite{MishraGR2024,Dasan2026}.

Knowing when gravitational-wave lensing can be recognized is equally
important for inferring the properties of the intervening matter. A
central quantity in models of strong gravitational lensing by galaxy
clusters is the high-magnification cross section, the area of the
source plane over which the magnification exceeds a given threshold
\cite{BlandfordNarayan1986,Oguri2018}. Combined with the source
population and the unlensed signal strengths, this cross section helps
us estimate how many distant binaries magnification can bring within
reach. To constrain the source and lens populations from event counts
and time delays, however, we also need to know how many of those
magnified signals can actually be recognized as lensed
\cite{XuEzquiagaHolz2022,Caliskan2023,GutierrezLagos2025}. Searches
for repeated events and waveform distortions in ground-based data from
the third observing run and the first part of the fourth found no
convincing evidence for strong lensing, and this null result already
places model-dependent constraints on both populations
\cite{LVKO3Lensing2024,LVKGWTC4Lensing2025}. For a long inspiral
observed from space, several images of the same binary can overlap
coherently in a single record, while delayed signals from other images
may already have evolved out of the observing band
\cite{Caliskan2023,WuLiuLiao2026}. Even if the foreground mass
distribution is known exactly, passing from high-magnification cross
sections to identifiable event counts therefore requires a selection
function that depends on the source waveform, frequency band, and
observing window.

Lensing caustics provide a natural entry point for studying this
selection problem. Most of the high-magnification cross section of a
galaxy cluster lies near folds and cusps
\cite{SchneiderEhlersFalco1992,SchneiderWeiss1992,VujevaCluster2025,LoEtAl2025,Vujeva2026}.
As a source approaches a caustic, two or three geometrical images
merge, their magnifications diverge, and their relative time delays
vanish
\cite{SchneiderEhlersFalco1992,SchneiderWeiss1992,LoEtAl2025,Congdon2008}.
At finite wavelength, diffraction regularizes this geometrical
divergence and sets the angular scale of the bright region, imprinting
its frequency dependence directly on coherently observed gravitational
waveforms
\cite{BerryUpstill1980,Berry2021,DeguchiWatson1986,Nakamura1998,TakahashiNakamura2003,Dai2018}.
Advances in numerical wave optics now allow us to compute diffraction
and interference in complex, nonaxisymmetric lenses
\cite{TambaloMethods2023,VillarrubiaRojo2025}, yet the enduring appeal
of local caustic theory lies in its universality. After suitable
rescalings, lenses with very different mass distributions produce the
same dimensionless diffraction pattern near an ordinary cusp
\cite{BerryUpstill1980,Berry2021}. What remains to be determined is how
far this universal local description goes in predicting the detectable
source area and whether a magnified signal can be identified as lensed.

Earlier studies of random focusing, stellar microlensing,
and cluster caustics have examined caustic statistics and their
connection to high magnification
\cite{Berry1977,Kaplan2002,Metzger2010,Patsyk2020,Heller2021,Mao1992,MeenaBagla2020,MeenaEtAl2021},
and recent calculations have mapped gravitational-wave diffraction and
waveform distortions near an ordinary cusp in dimensionless source
coordinates \cite{Ezquiaga2025}. Turning a universal pattern into a
physical detectable area averaged over a foreground, however, requires
knowing how the diffraction widths are distributed among the cusps
that actually form. The same derivatives of the lensing
potential that set those widths also enter the statistical weight of
cusp formation. Whether a foreground that produces more cusps
brings more binaries within reach depends on how bright
those cusps are and how much of the source plane they cover.

Recognizing the magnification poses a different problem. As a
source approaches a caustic, the magnifications of the merging
images grow while their relative delays shrink. The amplification
of the core can then vary slowly across a narrow inspiral band,
allowing an unlensed waveform with shifted luminosity distance,
arrival time, or intrinsic binary parameters to absorb much of the
signal \cite{JungShin2019,LiaoTianDing2020,Brando2025,Bondarescu2023}.
In a structured galaxy cluster, the same source can also form images
well outside the caustic core \cite{VujevaCluster2025,Diego2019,Mishra2021},
and their longer delays relative to the core can imprint pronounced
interference fringes across the observing band
\cite{WuLiuLiao2026,BulashenkoUbach2022}. Recent analyses have
examined overlapping two-image beats
\cite{WuLiuLiao2026,Bondarescu2023,Ali2023}, multi-image
templates in elliptical four-image configurations
\cite{Ali2026}, and how outer images perturb the matched-filter
detection peak near a fold caustic \cite{MoresoSerra2026}. Here
we address a complementary aspect of lensing identification.
Near a caustic, the merging images can themselves leave a small
residual after the best unlensed waveform is subtracted, so the
surviving parts of the core and companion fields can reinforce
or partly cancel each other. Even when the local caustic core
is described accurately, whether the lensing signature survives
parameter refitting therefore depends on the amplitude, delay,
and phase of external companion images together with the fine
diffraction structure of the core itself.

Our aim is to identify the physics needed to relate cluster lens
models to identifiable event counts. A full rate forecast lies
beyond the scope of this work. In Sec.~\ref{sec:detection} we
describe wave propagation through a lens, define our detection
and identification criteria, and show how a narrow band can hide
strong magnification. In Sec.~\ref{sec:geometry} we relate cusp
formation to diffraction widths, derive the threshold scaling of
the detectable area in a perturbed fold, and test the local
approximation in a reconstructed model of Abell~2744.
Section~\ref{sec:selection} examines how image delays, amplitudes,
and the observing window affect fringe visibility. In
Sec.~\ref{sec:actual_cusp_spectrum} we follow the interference
that survives an unlensed fit in a four-year LISA simulation
and examine its effect on lensing evidence in noisy data.
We discuss implications for searches and event rates in
Sec.~\ref{sec:discussion}.

\section{Gravitational-wave lensing and observables}
\label{sec:detection}

\subsection{Lensing of gravitational waves from binaries}
\label{sec:propagation}

Consider a black hole binary in a quasicircular orbit at
redshift $z_s$ behind a lens at $z_l$. For either polarization
we write the unlensed waveform as $h_0(f)=A(f)e^{i\varphi_0(f)}$.
In the weak-field limit a static thin lens multiplies both
polarizations by the same complex amplification factor to
leading order \cite{TakahashiNakamura2003,Caliskan2023},
\[
 h_L(f,\bm{\beta})=F(f,\bm{\beta})h_0(f).
\]
The diffraction integral sums the contributions from all
paths with their relative phases
\cite{DeguchiWatson1986,Nakamura1998,Suyama2005},
\begin{align}
 F(f,\bm{\beta})&=\frac{W}{2\pi i}\int \dd^2\bm{\theta}\,
 e^{iW\Phi(\bm{\theta};\bm{\beta})},\nonumber\\
 \Phi(\bm{\theta};\bm{\beta})&=\frac{1}{2}|\bm{\theta}-\bm{\beta}|^2-\Psi(\bm{\theta}),
 \nonumber\\
 W&=2\pi fT_0,\qquad T_0=\frac{(1+z_l)D_lD_s}{c_{\rm light}D_{ls}}.
 \label{eq:propagation_integral}
\end{align}
Here $\bm{\theta}$ and $\bm{\beta}$ are the image and source
angles, $\Psi$ is the lensing potential, and $D_l$, $D_s$, and
$D_{ls}$ are the angular diameter distances to the lens, to the
source, and from lens to source, respectively. When angles are
measured in arcseconds, $T_0$ includes the square of the conversion
factor to radians.

The stationary points of the Fermat potential $\Phi$ satisfy
$\bm{\beta}=\bm{\theta}-\nabla\Psi$. For well-separated,
nondegenerate images the stationary phase approximation gives
\begin{equation}
 \begin{gathered}
  F_{\rm GO}(f,\bm{\beta})=\sum_j|\mu_j|^{1/2}
  e^{2\pi if\Delta t_j-i\pi n_j/2},\\[2pt]
  \mu_j=\left[\det\Phi_{,ab}(\bm{\theta}_j)\right]^{-1},
  \quad \Delta t_j=T_0(\Phi_j-\Phi_{\rm ref}),
 \end{gathered}
 \label{eq:coherent_stationary_paths}
\end{equation}
where $\mu_j$ is the signed magnification and the delays $\Delta t_j$
are measured relative to a common reference $\Phi_{\rm ref}$. The Morse
index $n_j=0,1,2$ counts the negative Hessian eigenvalues at image $j$
\cite{MoresoSerra2026} and is twice the index used in
Ref.~\cite{DaiVenumadhav2017}. We omit the overall phase
$e^{iW\Phi_{\rm ref}}$.

Two stationary points coalesce at a fold and three at a cusp.
As their regions of stationary phase overlap, the combined
field requires a uniform diffraction approximation
\cite{Ezquiaga2025,MoresoSerraBulashenko2025}. Other images of
the same source can interfere with the merging images wherever
they overlap in time and frequency.
We use a fold perturbed by a Gaussian random potential to study
local caustic statistics and a reconstructed potential of
Abell~2744 to follow both merging and external paths through the
same lens.

\subsection{Detection and lensing identification}
\label{sec:recovery}

A magnified signal from a distant binary can match the amplitude
of an unlensed signal from a nearer one. If the amplification
factor has the form $F(f)=a\,e^{2\pi if\tau}$ throughout the band,
with $a$ a complex constant, an unlensed template can reproduce
the signal by adjusting the amplitude, initial phase, and arrival
time. For a general $F$ we measure the residual after fitting
with the complex inner product~\cite{Dai2018}
\[
 (h_1\mid h_2)=4\int_0^\infty\frac{h_1^*(f)h_2(f)}{S_n(f)}\,\dd f,\quad
 \|h_1\|^2=(h_1\mid h_1),
\]
with one-sided noise power spectral density $S_n$.
For unlensed templates $h_{\vlam}$ parametrized by the intrinsic
binary parameters and arrival time $\tau$, the fitting factor
is \cite{Mishra2024}
\begin{equation}
 \mathrm{FF}=\max_{\vlam}
 \frac{|(h_{\vlam}\mid h_L)|}
 {\|h_{\vlam}\|\|h_L\|}.
 \label{eq:source_family_selection}
\end{equation}
Fitting a complex amplitude projects the signal onto the
template. The recovered signal-to-noise ratio (SNR) and the
minimum residual SNR
$\rres=\min_{a,\vlam}\|h_L-a h_{\vlam}\|$ satisfy
\begin{equation}
 \rrec=\rho_{\rm opt}\mathrm{FF},\qquad
 \rres=\rho_{\rm opt}\sqrt{1-\mathrm{FF}^2},
 \label{eq:snr_decomposition}
\end{equation}
where $\rho_{\rm opt}=\|h_L\|$. As in studies of gravitational-wave
microlensing \cite{JungShin2019,Mishra2024}, we use $\rres$ to
quantify the lensing signature. When $\mathrm{FF}$ is close
to unity, the fit recovers nearly all the signal power but
leaves little trace of the lensing.

Any unit template $\widehat h$ in the family gives
\[
 \rtrial=|(\widehat h\mid h_L)|\le\rrec,\qquad
 \rres\le\sqrt{\rho_{\rm opt}^2-\rtrial^2}.
\]
One trial fit can place the residual below threshold. Establishing
that it stays above threshold requires a lower bound over the
entire family.

For detection and identification thresholds $\rho_*$ and
$\zeta$, we define the recovery area and its identifiable subset by
\begin{align}
 \Omega_{\rm rec}&=\int_{\mathcal R_\beta}\dd^2\bm{\beta}\,
 \ind[\rrec\ge\rho_*],\nonumber\\
 \Omega_{\rm joint}&=\int_{\mathcal R_\beta}\dd^2\bm{\beta}\,
 \ind[\rrec\ge\rho_*]\ind[\rres\ge\zeta].
 \label{eq:fixedbox_areas}
\end{align}
As in a lensing cross section \cite{BlandfordNarayan1986}, we
count each source position once. The difference
$\Omega_{\rm rec}-\Omega_{\rm joint}$ is the area over which the
binary is detectable but its magnification goes unrecognized.
We adopt $\rho_*=16$ and $\zeta=3$ unless stated otherwise.
In zero noise the latter corresponds to $\Delta\chi^2=9$
between the best unlensed fit and the true signal. The Bayesian
evidence in noisy data also depends on the lens models and
priors (Sec.~\ref{sec:observing_model}).

To isolate the local caustic contribution, we sum the recovery
areas computed from the diffraction field of each group of
merging images alone. This sum $\Omega_{\rm loc}$ counts
overlapping regions once per group. Even for disjoint regions,
external images of the same source can alter both $\rrec$ and
$\rres$.

\subsection{A narrow-band inspiral in LISA}
\label{sec:narrow_band}

To apply these criteria to space-based observations and see why strong
caustic magnification can stay hidden, consider a slowly inspiraling
binary that sweeps through only a narrow band in four years. For
source-frame masses $m_1$ and $m_2$, let $M_z=(1+z_s)(m_1+m_2)$ and
$\eta=m_1m_2/(m_1+m_2)^2$. The redshifted chirp mass
$\mathcal M_z=M_z\eta^{3/5}$ sets the observed chirp rate of the
dominant quadrupole. At Newtonian order~\cite{Robson2019,WuLiuLiao2026},
\[
 \dot f=\frac{96}{5}\pi^{8/3}
 \left(\frac{G\mathcal M_z}{c_{\rm light}^3}\right)^{5/3}f^{11/3}.
\]

Our benchmark is a nonspinning $50+50\,\Msun$ binary at $z_s=5$
($M_z=600\,\Msun$, luminosity distance $D_L\simeq46.7$ Gpc).
Integrating back four years from $3.00$ mHz gives an initial
frequency of $2.65$ mHz. With the Newtonian inspiral and the
LISA noise spectrum of Ref.~\cite{Robson2019}, its unlensed
SNR is $\rho_{0,N}\simeq0.28$, rms over sky position and
orientation. At fixed distance and mass ratio, heavier binaries
are louder and sweep a wider band before reaching $3$ mHz.
Here detection requires strong magnification, yet the narrow
band makes that magnification difficult to recognize.

To see why, consider a fixed band and fit only the complex
amplitude and arrival time \cite{Ezquiaga2025,MoresoSerra2026}.
With the intrinsic parameters fixed, the common inspiral phase
cancels from Eq.~\eqref{eq:source_family_selection}.
In Sec.~\ref{sec:gaussian_recovery} we use the Newtonian
amplitude $A_N(f)\propto f^{-7/6}$ in the stationary phase
approximation \cite{Robson2019,TakahashiNakamura2003}. For the
cluster spectra in Sec.~\ref{sec:recovery_stability} we use the
post-Newtonian (PN) TaylorF2ReducedSpin waveform~\cite{Ajith2011}.
With $\rho_0=\|h_0\|$ evaluated over the observing band, we
define the normalized spectral weight and the corresponding average
\[
 w(f)=\frac{4|h_0(f)|^2}{\rho_0^2 S_n(f)},\qquad
 \avg{G}=\int_0^\infty w(f)\,G(f)\,\dd f,
\]
where $w(f)$ vanishes outside the band.
Optimizing only the arrival time then gives the recovered SNR
\begin{equation}
 \rho_{\rm rec,fix}=\rho_0\max_\tau
 \left|\Avg{F(f)e^{-2\pi if\tau}}\right|.
 \label{eq:core_recovery_gate}
\end{equation}

Write $\bar f=\avg{f}$ and $\sigma_f^2=\avg{(f-\bar f)^2}$.
If $F$ is smooth and nonzero across a sufficiently narrow band,
\[
 F(f)\simeq F(\bar f)\left[1+
 \left(\frac{\dd\ln|F|}{\dd f}+i\frac{\dd\arg F}{\dd f}\right)_{\bar f}
 (f-\bar f)\right].
\]
A complex amplitude absorbs $F(\bar f)$ and a time shift
absorbs the linear phase. The amplitude slope leaves a component
along $(f-\bar f)h_0$, orthogonal to $h_0$ since $\avg{f-\bar f}=0$.
The identity $\|(f-\bar f)h_0\|=\rho_0\sigma_f$ then gives the
leading fractional residual at fixed intrinsic parameters,
\begin{equation}
 \frac{\rho_{\rm res,fix}}{\rho_{\rm rec,fix}}
 \simeq\frac{\sigma_f}{\bar f}
 \left|\frac{\dd\ln|F|}{\dd\ln f}\right|_{f=\bar f}.
 \label{eq:narrowband_information_selection}
\end{equation}
Only the fractional variation of $|F|$ across the band enters
at this order. Refitting the binary parameters can absorb part
of this variation \cite{JungShin2019,LiaoTianDing2020,Brando2025,Bondarescu2023}.

For our binary $\sigma_f/\bar f\simeq0.035$. At the center of
an ordinary cusp $|F_{\rm Pe}|\propto f^{1/4}$
[Eq.~\eqref{eq:uniform_cusp_response}], giving a residual below
one percent of the recovered SNR. As in ground-based
microlensing studies \cite{JungShin2019,Bondarescu2023}, strong
magnification can lift the signal above threshold while leaving
little measurable distortion.

A delayed external image can produce fringes even across this
narrow band. The delay also determines which part of the
inspiral reaches the detector during the observation
\cite{Caliskan2023,WuLiuLiao2026}. Let $h_{\rm src}$ denote the
two polarizations of the unlensed signal. Lensing acts on
$h_{\rm src}$ before the time-dependent detector response
$\mathcal R_k$ and the observing window $\mathcal W_T$.
The signal recorded in channel $k$ is
\begin{equation}
 d_{k,T}=\mathcal W_T\mathcal R_k[\mathcal F_\Psi h_{\rm src}] .
 \label{eq:observation_operator}
\end{equation}
In frequency space $\mathcal F_\Psi$ multiplies both polarizations
by $F$ and reduces to the identity for unlensed templates.

For the four-year LISA simulation in Sec.~\ref{sec:actual_cusp_spectrum}
we fit the $A$ and $E$ channels jointly over $2.65$--$3.00$ mHz.
We apply the same low-frequency response \cite{Cutler1998,Marsat2021}
and window to signal and templates, then whiten both with the
windowed noise covariance. For both signal and templates we use
only the dominant quadrupole of IMRPhenomD~\cite{Husa2016,*Khan2016}.
At fixed sky position we optimize two
complex polarization amplitudes analytically for each choice of
masses, common aligned spin, and arrival time
(Sec.~\ref{sec:projected_interference}).

We first determine the area of the source plane over which
the local diffraction field of the merging images alone
suffices for detection.

\section{Cusp formation and the detectable source area}
\label{sec:geometry}

\begin{figure*}[t]
\centering
\includegraphics[width=\textwidth]{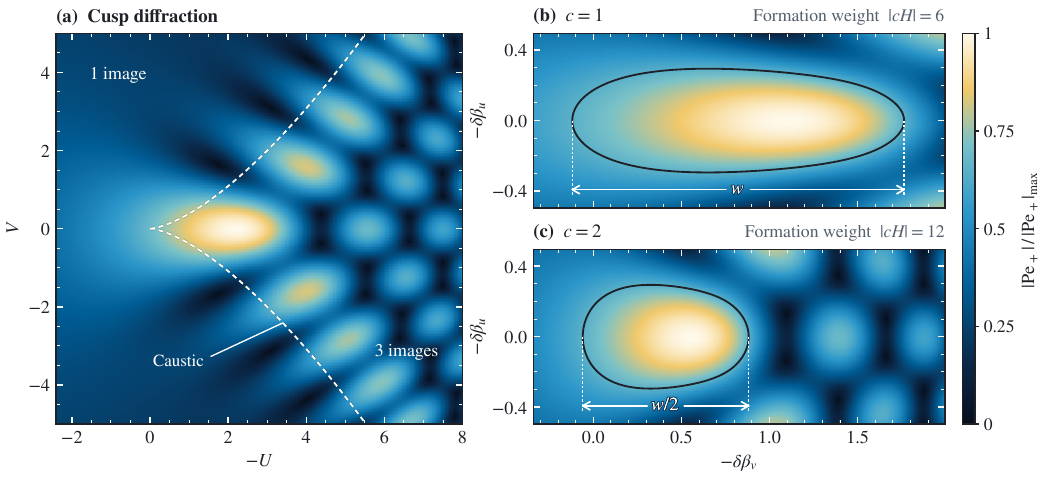}
\caption{Diffraction near an ordinary cusp. (a) Normalized modulus of
$\Pe_+$ at $f_0$. The dashed caustic $4U^3+27V^2=0$ separates
the regions with one and three local images. (b,c) The same
pattern in source coordinates (model units), with common axes and
color scale. For $r=1$ and $W_0=4$, we set $h_4=9$ in (b) and
$18$ in (c) to keep $H=6$. Doubling $c$ doubles the formation
weight $|cH|$ and halves the width of the central lobe along
$\delta\beta_v$. The arrows show the full widths $w$ and $w/2$
at $65\%$ of the peak amplitude (black contours). The statistical window
in Appendix~\ref{app:fold_statistics} covers only part of (a).}
\label{fig:cusp_geometry}
\end{figure*}

The diffraction pattern near an ordinary cusp has a universal
form, yet its angular extent and peak amplification can vary
widely from one lens to another. To predict a recovery area we
need the distribution of these scales among the cusps that form.

\subsection{Diffraction and cusp formation}
\label{sec:cusp_diffraction}

At an ordinary cusp, the Hessian of the Fermat potential has
eigenvalues $0$ and $r\ne0$ along eigenvectors $\bm{n}$ and
$\bm{m}$. In local image coordinates $(u,v)$ and source
offsets $(\delta\beta_u,\delta\beta_v)$ aligned with this frame,
$\Phi_{uu}=\Phi_{uuu}=0$. Under the cusp scaling $v\sim u^2$, the leading potential is
\[
 \Phi(u,v)=\frac{r}{2}v^2+\frac{c}{2}u^2v+\frac{h_4}{24}u^4
 -\delta\beta_u u-\delta\beta_v v,
\]
with $c=\Phi_{uuv}$ and $h_4=\Phi_{uuuu}$. Eliminating $v$ at its
stationary point $v_s(u)=(\delta\beta_v-cu^2/2)/r$ yields the reduced
potential \cite{BerryUpstill1980,SchneiderWeiss1992}
\begin{equation}
 \Phi_{\rm red}=\Phi_0+\frac{Hu^4}{24}
 +\frac{c\,\delta\beta_v}{2r}u^2-\delta\beta_u u,
 \quad H=h_4-\frac{3c^2}{r},
 \label{eq:reduced_fourth}
\end{equation}
where $\Phi_0$ absorbs terms independent of $u$. Coupling to
the noncritical direction modifies the quartic coefficient along
$\bm{n}$, matching $r=T_{11}$, $c=T_{122}$, and
$H=-3\gamma$ in Ref.~\cite{Ezquiaga2025}.

At a reference frequency $f_0$, we define the coherence scale and
dimensionless source coordinates
\begin{equation}
 \begin{gathered}
 W_0=2\pi f_0T_0,\qquad
 q_C=\left(\frac{6}{W_0|H|}\right)^{1/4},\\[2pt]
 U=\frac{W_0q_C^2c\,\delta\beta_v}{r},\qquad
 V=-W_0q_C\delta\beta_u.
 \end{gathered}
 \label{eq:cusp_controls}
\end{equation}
Over a distance $q_C$ along $\bm{n}$, the quartic phase
varies by order unity, setting the image-plane width over which
waves add coherently. At $f=\nu f_0$, integrating over $v$ and
setting $u=q_C\nu^{-1/4}t$ yields the uniform Pearcey
approximation \cite{Pearcey1946},
\begin{align}
 F_{\rm Pe}(f)&=P_C\nu^{1/4}\Pe_\sigma(U\sqrt{\nu},V\nu^{3/4})e^{i\varphi_C(f)},
 \nonumber\\[2pt]
 P_C&=\frac{W_0^{1/4}}{\sqrt{2\pi|r|}}
               \left(\frac{6}{|H|}\right)^{1/4},\nonumber\\[2pt]
 \Pe_\sigma(U,V)&=\int_{\mathbb R}
 e^{i(\sigma t^4/4+Ut^2/2+Vt)}\,\dd t,
 \label{eq:uniform_cusp_response}
\end{align}
where $\sigma=\sgn H$ and $\varphi_C(f)$ collects the reference
propagation phase and noncritical Morse phase. At $U=V=0$, the
Pearcey integral is constant, so the frequency dependence of
$|F_{\rm Pe}|$ comes entirely from the factor $\nu^{1/4}$.

Equation~\eqref{eq:cusp_controls} maps unit shifts in $V$ and
$U$ to physical widths $\Delta\beta_u$ and $\Delta\beta_v$ and
defines the source area element,
\begin{equation}
 \begin{gathered}
 \Delta\beta_u=\frac{1}{W_0q_C},\qquad
 \Delta\beta_v=\frac{|r|}{W_0q_C^2|c|},\\[2pt]
 \dd^2\bm{\beta}=J_\beta\,\dd U\,\dd V,\qquad
 J_\beta=\frac{|r|}{|c|W_0^2q_C^3}.
 \end{gathered}
 \label{eq:cusp_source_jacobian}
\end{equation}
At fixed $r$ and $c$, a smaller $|H|$ widens the coherent
image-plane region, making the pattern brighter over a smaller
area of the source plane. Each cusp contributes to the total
recovery area through the physical area of its diffraction pattern
above threshold. Averaging over a foreground lens therefore also
requires the statistical weight with which cusps of given
diffraction scales form.

To count cusps, let $\lambda_n$ denote the critical Hessian
eigenvalue. On the critical curve $\lambda_n=0$, the critical
eigenvector $\bm{n}$ becomes tangent to the curve where
$g\equiv D_{\bm{n}}\lambda_n=0$. Isolated common zeros are
ordinary cusps when $r,c,H\ne0$ \cite{MeenaBagla2020}. The delta functions $\delta(\lambda_n)\delta(g)$ pick out
these zeros. To count each one once we must weight it by the
absolute Jacobian of $(\lambda_n,g)$ with respect to $(u,v)$.
At a cusp $\nabla\lambda_n=c\bm{m}$, so
only the derivative of $g$ along the critical curve is needed.

Because $\bm{n}$ is a unit eigenvector of the Hessian,
differentiating $\lambda_n=D^2\Phi(\bm{n},\bm{n})$ along
$\bm{n}$ and projecting the differentiated eigenvalue equation onto
$\bm{m}$ yield
\[
 g=D^3\Phi(\bm{n},\bm{n},\bm{n}),\qquad
 D_{\bm{n}}\bm{n}=-\frac{c}{r}\bm{m}.
\]
The rotation rate $-c/r$ is precisely $v_s''(0)$ in the diffraction
calculation. Each of the three arguments in $g$ therefore contributes
$-c^2/r$ upon differentiation, giving
\begin{equation}
 D_{\bm{n}}g=h_4-\frac{3c^2}{r}=H,\qquad
 \left|\det\frac{\partial(\lambda_n,g)}{\partial(u,v)}\right|=|cH|.
 \label{eq:formation_weight}
\end{equation}
The same $H$ that sets the diffraction phase in
Eq.~\eqref{eq:reduced_fourth} therefore governs how rapidly
$g$ changes along the critical curve. An equivalent eigenframe
combination appears in caustic skeleton analyses of the cosmic
web \cite{Feldbrugge2025}. Here its main consequence appears
once we combine cusp formation with the physical area element.

Multiplying the formation weight by the source area element in
Eq.~\eqref{eq:cusp_source_jacobian} gives
\begin{equation}
 |cH|J_\beta=
 \frac{|r||H|^{7/4}}{6^{3/4}W_0^{5/4}}.
 \label{eq:count_area_cancellation}
\end{equation}
As Fig.~\ref{fig:cusp_geometry}(b,c) illustrates, doubling $|c|$
at fixed $r$ and $H$ doubles the formation weight and halves the
source area. Only the explicit factors of $|c|$ cancel. The
dependence on $c$ through $H$ and the distribution of derivatives
remains.

With $\mathcal A_{\rm sel}$ the area in $(U,V)$ above threshold,
each cusp contributes $J_\beta\mathcal A_{\rm sel}$. For a smooth
random potential with isolated ordinary cusps in an image region
$\mathcal A$ and a nondegenerate joint density of $(\lambda_n,g)$,
the weighted Kac--Rice formula \cite{Armentano2025} gives
\begin{align}
 \mathbb E\Omega_{\rm loc}
 &=\int_{\mathcal A}\dd^2\bm{\theta}\,p_{\lambda_n,g}(0,0;\bm{\theta})\nonumber\\
 &\quad\times\mathbb E\!\left[
 |cH|J_\beta\mathcal A_{\rm sel}
 \mid\lambda_n=g=0;\bm{\theta}\right].
 \label{eq:general_marked_source_measure}
\end{align}
Similar Jacobian weights appear in Gaussian peak statistics,
stochastic microlensing, and random diffraction
\cite{BBKS1986,Petters2009,BerryUpstill1980,BerryHannay1983}.
Because formation weight and threshold area are averaged jointly,
a foreground rich in cusps can still have a small recovery area
if its cusps are too faint or too narrow.

\subsection{Threshold scaling in a perturbed fold}
\label{sec:gaussian_recovery}

To examine this competition explicitly, we consider a large-scale
fold perturbed by a Gaussian random potential $\psi$,
\[
 \Phi(x,y)=\frac{b}{6}x^3+\frac{r}{2}y^2-\psi(x,y)-\beta_x x-\beta_y y,
\]
where $b>0$ is the unperturbed critical eigenvalue gradient.
Because the Hessian of $\psi$ governs the local distortion, we
isolate the perturbation scale $\ell$ at fixed tidal variance
$\sigma_{\rm tid}^2$,
\[
 C_\psi(\Delta\theta)=\sigma_\psi^2 e^{-(\Delta\theta)^2/(2\ell^2)},
 \quad
 \sigma_{\rm tid}^2=\langle\psi_{xx}^2\rangle=\frac{3\sigma_\psi^2}{\ell^4},
\]
holding the fold parameters, cuts on normalized derivatives, and
diffraction window fixed (Appendix~\ref{app:fold_statistics}).

To leading order in $\sigma_{\rm tid}/|r|\ll1$ the cusp conditions are
$bx=\psi_{xx}$ and $b=\psi_{xxx}$. The fluctuating tidal gradient
has rms $\sigma_g=\sqrt5\,\sigma_{\rm tid}/\ell$, so canceling $b$
becomes rare above $\ell_*=\sqrt5\,\sigma_{\rm tid}/b$. Integrating
across the critical band yields the mean cusp count per unit fold
length,
\[
 n_c=\frac{p_g(0)}{b}\,\mathbb E\!\left[|cH|\mid g=0\right],\quad
 p_g(0)=\frac{e^{-\ell^2/(2\ell_*^2)}}{\sqrt{2\pi}\,\sigma_g}.
\]
Since $-3c^2/r$ is suppressed by $\sigma_{\rm tid}/|r|$ relative
to $\psi_{xxxx}$, at leading order $c\simeq-\psi_{xxy}$ and
$H\simeq-\psi_{xxxx}$ have rms values scaling as $\ell^{-1}$ and
$\ell^{-2}$, respectively (Appendix~\ref{app:fold_statistics}). For fixed cuts
on the normalized derivatives, Eqs.~\eqref{eq:uniform_cusp_response}--%
\eqref{eq:formation_weight} then yield
\begin{equation}
 n_c\propto\ell^{-2}e^{-\ell^2/(2\ell_*^2)},\quad
 P_C\propto\ell^{1/2},\quad J_\beta\propto\ell^{-1/2}.
 \label{eq:count_width_amplitude_scalings}
\end{equation}
As perturbations become smoother, the quartic phase varies more
slowly along $\bm{n}$, broadening the coherent image-plane
width $q_C\propto\ell^{1/2}$ and brightening the core while
shrinking $\Delta\beta_u\propto\ell^{-1/2}$ at fixed
$\Delta\beta_v$. Smoother perturbations therefore produce fewer
cusps, each brighter over a smaller source area.

With the Newtonian weight $w(f)\propto f^{-7/3}/S_n(f)$, we
select the isolated cusp core wherever
Eq.~\eqref{eq:core_recovery_gate} gives
$\rho_{\rm rec,fix}(F_{\rm Pe})\ge\rho_*$, with no residual cut.
At fixed normalized derivatives and $(U,V)$, $\Pe_\sigma$ is
independent of $\ell$ across the band. Once the fit absorbs the
overall phase and delay, $\rho_{\rm rec,fix}\propto P_C\propto\ell^{1/2}$,
so rescaling $\ell\to a^2\ell$ and $\rho_*\to a\rho_*$ leaves
the selected region in $(U,V)$ unchanged. For a fixed length of
critical band, Eq.~\eqref{eq:general_marked_source_measure} gives
\begin{equation}
 \mathbb E\Omega_{\rm loc}(a^2\ell,a\rho_*)
 =a^{-5}\exp\!\left[\frac{(1-a^4)\ell^2}{2\ell_*^2}\right]
 \mathbb E\Omega_{\rm loc}(\ell,\rho_*).
 \label{eq:gaussian_recovery_similarity}
\end{equation}
Within the leading Gaussian and quartic approximations, this
similarity holds for any $a>0$, with cusp abundance contributing
$a^{-4}$ and the physical area per cusp contributing $a^{-1}$.
Where the exponential factor varies slowly, the peak position
and height follow
\[
 \ell_{\rm peak}\propto\rho_*^2,\qquad
 \mathbb E\Omega_{\rm loc}^{\rm peak}\propto\rho_*^{-5}.
\]
The same $-5$ exponent arises in geometrical optics for sources
just outside a fixed cusp. At high absolute magnification $\mu$,
the single local image has SNR proportional to $\sqrt{\mu}$ and
cross section $\sigma(>\mu)\propto\mu^{-5/2}$
\cite{BlandfordNarayan1992,Mao1992,SchneiderWeiss1992}.
In the perturbed fold, raising $\rho_*$ selects smoother
foreground scales ($\ell_{\rm peak}\propto\rho_*^2$), combining
fewer cusps ($\rho_*^{-4}$) with a narrower diffraction area
per cusp ($\rho_*^{-1}$).

\begin{figure*}[t]
\centering
\includegraphics[width=\textwidth]{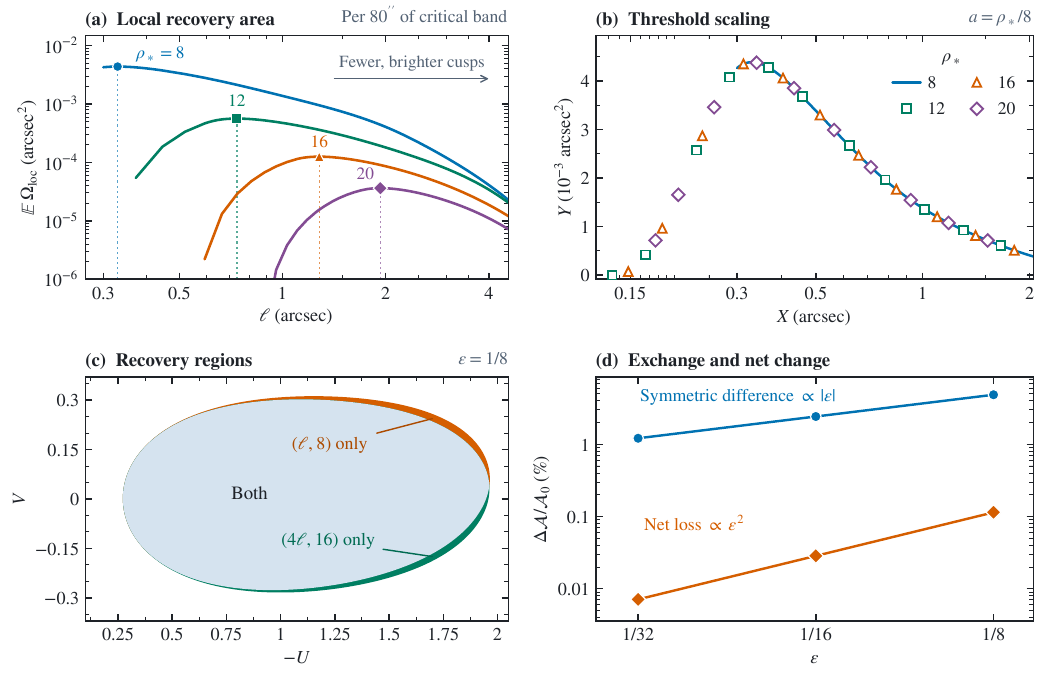}
\caption{Local recovery in a fold perturbed by a Gaussian random
potential at fixed tidal variance. (a) Mean recovery area per
$80\,\as$ of critical band. Filled symbols mark the peaks.
(b) With $a=\rho_*/8$, the coordinates
$X=\ell/a^2$ and
$Y=a^5 e^{(\ell^2-X^2)/(2\ell_*^2)}\mathbb E\Omega_{\rm loc}$
bring the four curves into coincidence. The line gives the
$\rho_*=8$ result and open symbols the higher thresholds.
(c) Recovery regions at corresponding control points for
$(\ell,8)$ and $(4\ell,16)$ with higher-order terms included
at $\epsilon=1/8$. Orange and green mark the regions lost
and gained, respectively, under this rescaling.
(d) $\Delta\mathcal A$ denotes the area of the symmetric difference
(blue) or the net loss (orange), each expressed as a percentage of
the common quartic area $\mathcal A_0$. Symbols show direct integration and lines
the leading predictions from the quartic contour.}
\label{fig:selection_scales}
\end{figure*}

At small $\ell$, cusps are plentiful but mostly too faint to
cross threshold [Fig.~\ref{fig:selection_scales}(a)]. Raising
$\ell$ initially gains detectable area inside each diffraction
pattern faster than cusp abundance and width decline, until most
of the bright core is detectable and the latter effects take
over. Raising the threshold therefore selects smoother
perturbations despite lower cusp abundance, shifting the peak
from about $0.33$ to $1.28\,\as$ when $\rho_*$ doubles from 8
to 16. Including the exponential factor collapses all four
curves onto one profile [Fig.~\ref{fig:selection_scales}(b)].
At matched points the waveform and $\rho_{\rm res,fix}$ scale by
$a$, equivalent to replacing $\zeta$ by $\zeta/a$. Even at the
$\rho_*=16$ peak the largest residual in the quartic window is
only about $1.2$ after fitting complex amplitude and arrival time.

\subsection{Stability of the recovery area}
\label{sec:recovery_stability}

\begin{figure*}[t]
\centering
\includegraphics[width=\textwidth]{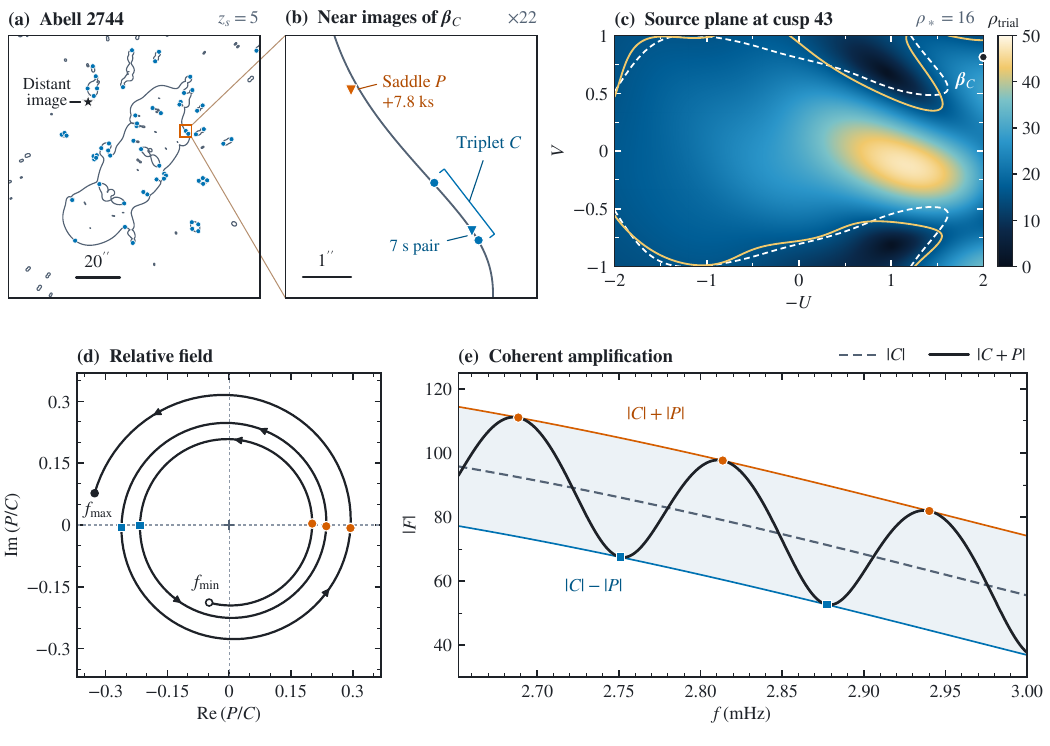}
\caption{Local recovery and multi-image interference in Abell~2744 at $z_s=5$.
(a) Dots on the critical curves map to the 63 selected cusps.
The star marks the distant minimum image of
$\bm{\beta}_C$. (b) The boxed region in (a) enlarged to show the triplet
(blue) and the fourth image (orange). Circles mark minima and
triangles mark saddles. North is up and west to the right in (a,b).
(c) Trial SNR $\rtrial$ near cusp 43 in the
reconstructed potential at fixed intrinsic parameters. The $\rtrial=16$
contours compare the quartic approximation (white dashed) with the
reconstruction (solid gold). The axes show $-U$ and $V$ evaluated
at $f_0=1$ mHz.
(d) Trajectory of $P/C$ with increasing
frequency for the triplet $C$ and fourth image $P$.
(e) Amplification by the triplet (dashed) and all four near images
(solid black), with the envelopes $|C|\pm|P|$. In (d,e) orange circles and blue squares mark samples
nearest to relative phases of $0$ and $\pi$, respectively.}
\label{fig:cluster_interference}
\end{figure*}

The scaling above relies on the leading quartic potential, so we next
ask how higher-order terms affect both the total recovery area and
which individual sources cross threshold. Holding the leading formation
measure fixed with the cusp scaling $v\sim u^2$
\cite{SchneiderWeiss1992,Congdon2008}, we introduce a formal
ordering parameter $\epsilon$ to weight the next terms beyond
the quartic potential, expanding
$\Phi_\epsilon=\Phi_4+\epsilon\Phi_5+\epsilon^2\Phi_6+\cdots$
(with $\epsilon=1$ giving the unscaled expansion).
The leading corrections $u^5$, $u^3v$, and
$uv^2$ are odd in $u$. Since $V$ couples linearly to $u$, reflection
in a symmetric pupil gives, for the recovered SNR
$\rho_\epsilon\equiv\rho_{\rm rec,fix}(F_\epsilon)$ at fixed weights,
\begin{equation}
 \rho_\epsilon(U,V)=\rho_{-\epsilon}(U,-V).
 \label{eq:reflection_recovery}
\end{equation}

Let $\mathcal S_1$ and $\mathcal S_2$ be the regions selected at
$(\ell,\rho_*)$ and $(a^2\ell,a\rho_*)$ for matched normalized
derivatives. Their quartic contours coincide, whereas the
higher-order terms in $\Phi_5$ do not share the leading $\ell$
scaling and therefore shift the two contours differently. For
each region we expand the logarithm of the SNR ratio as
\[
 \ln\frac{\rho_{i,\epsilon}}{\rho_{*,i}}
 =G_0+\epsilon G_i+O(\epsilon^2),\qquad i=1,2.
\]
By Eq.~\eqref{eq:reflection_recovery}, $G_0$ is even in $V$ and
$G_1$ and $G_2$ are odd. For a smooth fit the relative outward shift along the
normal to the regular contour $G_0=0$ is
$\epsilon(G_2-G_1)/|\nabla G_0|$. Reflected segments contribute
opposite signed areas but equal unsigned areas, so in a
symmetric window whose boundary the contour meets transversely
away from corners we obtain
\begin{equation}
 |\mathcal S_2|-|\mathcal S_1|=O(\epsilon^2),\qquad
 |\mathcal S_2\triangle\mathcal S_1|=O(|\epsilon|).
 \label{eq:area_and_exchange}
\end{equation}
The same holds when comparing a quartic potential to its
higher-order extension at fixed $\ell$, so the area scaling
survives to first order even while individual source selections
exchange. Figure~\ref{fig:selection_scales}(c,d) illustrates
these gain and loss strips as $\rho_*$ doubles from 8 to 16 and
$\ell$ increases fourfold from about $0.33\,\as$. Halving
$\epsilon$ halves the symmetric difference and quarters the net
change, with both $\Phi_5^2$ and $\Phi_6$ entering at second
order (Appendix~\ref{app:fold_statistics}).

Because this cancellation rests on reflection symmetry, we test whether
it survives in an asymmetric galaxy cluster, where substructure alters
both local image geometry and multi-image interference
\cite{Diego2019,Mishra2021,Vujeva2026}. Specifically, we compare the
quartic approximation against a reconstruction of Abell~2744 at
$z_l=0.3072$ that includes cluster halos and member galaxies
\cite{Bergamini2023}.
At $z_s=5$ we select the 63 ordinary cusps with nonzero
quartic recovery area and disjoint source windows
[Fig.~\ref{fig:cluster_interference}(a)]. At each cusp we
compare the two potentials at the same physical source positions
and through the same finite aperture around the merging images
(Appendix~\ref{app:fold_statistics}).

For these static spectra we evaluate the 2PN amplitude of
TaylorF2ReducedSpin from \texttt{LALSimulation}~\cite{LALSuite},
since the common inspiral phase cancels from
Eq.~\eqref{eq:core_recovery_gate} at fixed intrinsic parameters. At each source position and for
both potentials, we optimize the arrival time with an
oversampled fast Fourier transform followed by local Newton
refinement, yielding a best-found trial SNR
$\rtrial\le\rho_{\rm rec,fix}$, and require $\rtrial\ge16$. Near cusp 43 the bright cores
nearly coincide, yet a small shift of the contour brings some
sources into the selection and moves others out
[Fig.~\ref{fig:cluster_interference}(c)].

Replacing the quartic potential by the reconstruction increases
the total recovery area of the 63 cusps by only $0.3\%$.
Yet the sources selected by only one of the two models occupy
an area equal to $5.1\%$ of the quartic total. Gains and losses
that cancel within individual cusps account for about $81\%$
of this symmetric difference, as measured by summing twice
the smaller of the gain and loss at each cusp. This local
cancellation is consistent with the reflection argument
despite the asymmetry of the lens.

The area comparison includes only the merging images in each
local aperture. For the source $\bm{\beta}_C$ marked in
Fig.~\ref{fig:cluster_interference}(c), a fourth image forms
well outside the triplet near cusp 43
[Fig.~\ref{fig:cluster_interference}(b)]. We next examine
whether interference with such an external path can reveal
lensing when the triplet alone lifts the binary above threshold.

\section{Coherent images and lensing signatures}
\label{sec:selection}

A bright caustic core does not guarantee a visible lensing
signature once the binary waveform is refitted. Below we derive
delay and amplitude bounds for external paths to leave a
measurable residual, then apply them to multi-image
configurations near selected cusps of Abell~2744.

\subsection{Delay and amplitude conditions}
\label{sec:companion_limits}

Images well outside a merging group \cite{GaudiPettersFold2002}
can arrive with much longer delays, and their visibility
depends on both delay and magnification
\cite{WuLiuLiao2026,Bondarescu2023,BulashenkoUbach2022,Ali2023,LiuMillilensing2023,Wadekar2026}.
Although the propagation phase $2\pi f\Delta t$ sets the
interference at a single frequency \cite{Congdon2008,Ezquiaga2025},
a constant phase across the observing band is absorbed by the
fit. Resolving a delay $\Delta t$ in the waveform is therefore
governed by the phase spread $2\pi\sigma_f|\Delta t|$.
For a slowly chirping binary the two scales can differ by orders
of magnitude, so strong single-frequency interference can still
leave little structure across the observed spectrum.

Consider two paths with constant amplification magnitudes $A_1$
and $A_2$. The centered autocorrelation
\[
 K(t)=\Avg{e^{2\pi i(f-\bar f)t}}
\]
differs from the noise-weighted autocorrelation of
Ref.~\cite{MoresoSerra2026} only by the phase factor
$e^{-2\pi i\bar f t}$. Its modulus gives the overlap with
a delayed copy of the signal. Fitting a complex amplitude at the
first arrival absorbs that path and the parallel component of
the second. Taking the better of the fits aligned to the two
arrivals gives
\begin{align}
 \rres&\le\rho_0\min(A_1,A_2)\sqrt{1-|K(\Delta t)|^2}\nonumber\\
 &\le\rho_0\min(A_1,A_2)\min(1,2\pi\sigma_f|\Delta t|).
 \label{eq:absolute_path_budget}
\end{align}
The second bound follows by averaging
$1-\cos[2\pi\Delta t(f-f')]$ over two independent draws from $w$
and using $1-\cos x\le x^2/2$. At short delays most of the weaker
path is absorbed by the fit, while at long delays the residual
cannot exceed the SNR of that path. In the well-separated limit
$K(\Delta t)\to0$, aligning the template to the brighter image
recovers the overlap $1/\sqrt{1+I}$ with flux ratio
$I=[\min(A_1,A_2)/\max(A_1,A_2)]^2$ \cite{Ali2023}, whereas
Eq.~\eqref{eq:absolute_path_budget} generalizes that limit to
finite bandwidth and finite delay.

Let $\rho_C=\|h_C\|$ and $\rho_P=\|h_P\|$ be the SNRs of the
merging group and its companion before coherent addition.
Suppose $\rres[h_C]<\zeta<\rho_C$. The angle between $h_C$ and
its best-fit template is $\arcsin(\rres[h_C]/\rho_C)$.
For $\rho_P<\rho_C$, adding $h_P$ rotates the signal by at most
$\arcsin(\rho_P/\rho_C)$. Rescaling the sum to the original SNR
$\rho_C$ preserves this angle, so reaching a residual of $\zeta$
after refitting requires
\begin{equation}
 \frac{\rho_P}{\rho_C}\ge
 \sin\!\left[\arcsin\frac{\zeta}{\rho_C}
                -\arcsin\frac{\rres[h_C]}{\rho_C}\right].
 \label{eq:needed_companion}
\end{equation}
For $\rho_P\ge\rho_C$ the bound is automatic. For
$\rres[h_C],\zeta\ll\rho_C$ it reduces to $\rho_P\gtrsim\zeta-\rres[h_C]$.
This necessary condition holds for any coherent sum of companion
paths. Above the bound the direction of rotation matters.

\subsection{Interference near a cluster cusp}
\label{sec:cluster_paths}

We return to the source $\bm{\beta}_C$ near cusp 43 in
Abell~2744. Its coordinates are $(U,V)=(-2,0.8125)$ at
$f_0=1$ mHz. The triplet alone brings
the binary above threshold in both potentials. The reconstruction
also gives a fourth image, a saddle, and a distant minimum
[Fig.~\ref{fig:cluster_interference}(a)--(c)]. We enlarge the
aperture of Sec.~\ref{sec:recovery_stability} to include the
saddle. For the triplet and saddle fields $C(f)$ and $P(f)$,
we Fourier transform the image-plane area per unit delay in
complementary pupils \cite{UlmerGoodman1995,TambaloMethods2023,VillarrubiaRojo2025},
using a common time origin to preserve their relative phase.
The corresponding waveforms are $h_C=C h_0$ and $h_P=P h_0$.

The two brightest images arrive about $7$ s apart and the third
about $500$ s earlier than their mean arrival time. Both delays
are shorter than $(2\pi\sigma_f)^{-1}\simeq1.6\times10^3$ s
for the PN inspiral. The saddle arrives about $7.8\times10^3$ s later. Across this band
where $C\ne0$, its field modulates the triplet intensity by
\[
 \frac{|C+P|^2-|C|^2}{|C|^2}
 =2\Re\!\left(\frac{P}{C}\right)+\left|\frac{P}{C}\right|^2.
\]
Even a faint image can be conspicuous because the interference term
is linear in its amplitude.

With increasing frequency, $|C|$ decreases while $|P|$ stays
nearly constant, causing $P/C$ to spiral outward
[Fig.~\ref{fig:cluster_interference}(d)]. Each turn produces one
fringe in Fig.~\ref{fig:cluster_interference}(e) with a spacing
of about $0.13$ mHz set by the saddle delay, oscillating between
the envelopes $|C|\pm|P|$. Because binary masses and aligned
spins typically vary the inspiral amplitude smoothly across a
narrow band \cite{JungShin2019,NguyenVo2026}, successive peaks
and troughs are harder to absorb in an unlensed fit.

Longer delays and more images alone need not help. Near cusp 156 at
$(U,V)=(1.25,0)$, the closest of four external images precedes the
triplet by roughly $95$ days. Even when the static PN fit optimizes
only the complex amplitude and arrival time at fixed intrinsic
parameters, it leaves $\rres[h_C]<0.26$ at $\rho_C\simeq26.43$.
At this fixed SNR, Eq.~\eqref{eq:needed_companion} requires
$\rho_P>2.74$ to reach $\zeta=3$, whereas the four external norms sum
to less than $2.23$, ruling out identification for any choice of their
phases in this static comparison.

A longer delay speeds up frequency modulation but also
separates the frequency intervals sampled during an
observation, since a path with delay $\Delta t_j$ samples the
inspiral at $t-\Delta t_j$. The distant minimum in
Fig.~\ref{fig:cluster_interference}(a) arrives $12.7$ yr before
the four near images, reaching about $5.96$ mHz by the time
they enter the band. Evaluating Eq.~\eqref{eq:observation_operator}
with the moving detector and observing window gives a whitened in-band norm
below $10^{-6}$ despite a static SNR of $0.60$
(Appendix~\ref{app:record_bounds}). The saddle, by contrast,
overlaps the triplet throughout nearly the entire observation
and produces almost three fringe cycles, which we next test
through a joint fit to both LISA channels.

\section{Identifying lensing in a four-year LISA observation}
\label{sec:actual_cusp_spectrum}

We apply the two-channel fit of Sec.~\ref{sec:narrow_band}
to the images near cusp~43. For the $(2,2)$ mode, IMRPhenomD
supplements the TaylorF2 inspiral phase with phenomenological
corrections~\cite{Husa2016,*Khan2016}. We allow no independent
tilt of the amplitude spectrum.
We first compare
triplet and four-image classifications across a continuous
source region in zero noise, then track how the minimum residual
evolves with companion amplitude, and finally examine source
displacement and Bayesian evidence in noisy data.

\subsection{Interference after waveform fitting}
\label{sec:projected_interference}

Let $\hC$ and $\hP$ be the whitened two-channel records of the
triplet and fourth-image pupil in zero noise, with norms $\rho_C$
and $\rho_P$. We write
\begin{equation}
 \begin{aligned}
  \vq_{s,\phi}&=\hC+s e^{i\phi}\hP,
  & D(s,\phi)&=\|\vq_{s,\phi}\|^2,\\[2pt]
  \qhat_{s,\phi}&=\frac{\vq_{s,\phi}}{\sqrt{D(s,\phi)}},
  & \xi&=\frac{s\rho_P}{\rho_C},
 \end{aligned}
 \label{eq:weighted_record}
\end{equation}
where $s\ge0$ scales the companion amplitude, $\phi$ shifts
its phase without changing its spectral shape, and $\xi$ is the
amplitude ratio before coherent addition. The reconstructed
lens gives $s=1$ and $\phi=0$. We use $\vq_{s,\phi}$ to track signal
strength and $\rho_C\qhat_{s,\phi}$ to compare shapes at fixed SNR.

At fixed $\vlam=(\mathcal M_z,\eta,\chi,\tau)$, with common
aligned spin $\chi$, fitting the two complex polarization
amplitudes projects the record onto a two-dimensional complex
subspace. As in the generalized $\mathcal F$-statistic
\cite{CornishPorter2007}, the maximization over four real
amplitudes is analytic. With projector $\Pi_{\vlam}$ and complement
$\Pi_{\vlam}^\perp=I-\Pi_{\vlam}$,
\[
 \rrec[\bm{h}]=\max_{\vlam}\|\Pi_{\vlam}\bm{h}\|,\quad
 \rres[\bm{h}]=\min_{\vlam}\|\Pi_{\vlam}^\perp\bm{h}\|.
\]
Equation~\eqref{eq:snr_decomposition} still holds with
$\mathrm{FF}=\rrec[\bm{h}]/\|\bm{h}\|$.

At each $\vlam$ the residuals $\hC^\perp=\Pi_{\vlam}^\perp\hC$
and $\hP^\perp=\Pi_{\vlam}^\perp\hP$ add coherently. Their combined
power $Q_{\vlam}$ before rescaling and its minimum
$Q_{\min}=\min_{\vlam}Q_{\vlam}$ over the family in
Appendix~\ref{app:record_bounds} determine the residual at fixed SNR,
\begin{equation}
 \begin{gathered}
  Q_{\vlam}(s,\phi)=\|\hC^\perp\|^2+s^2\|\hP^\perp\|^2
  +2s\Re\!\left[e^{i\phi}(\hC^\perp)^\dagger\hP^\perp\right],\\[3pt]
  \rres^2(s,\phi)\equiv\rres^2[\rho_C\qhat_{s,\phi}]
  =\rho_C^2\frac{Q_{\min}(s,\phi)}{D(s,\phi)}.
 \end{gathered}
 \label{eq:record_paired_projection}
\end{equation}
Because the fitted projection removes part of the overlap,
\[
 (\hC^\perp)^\dagger\hP^\perp
 =\hC^\dagger\hP-(\Pi_{\vlam}\hC)^\dagger(\Pi_{\vlam}\hP),
\]
the cross terms in the received signal and the residual can
have opposite signs. We omit $\phi$ from the arguments at $\phi=0$.

\begin{figure*}[t]
\centering
\includegraphics[width=\textwidth]{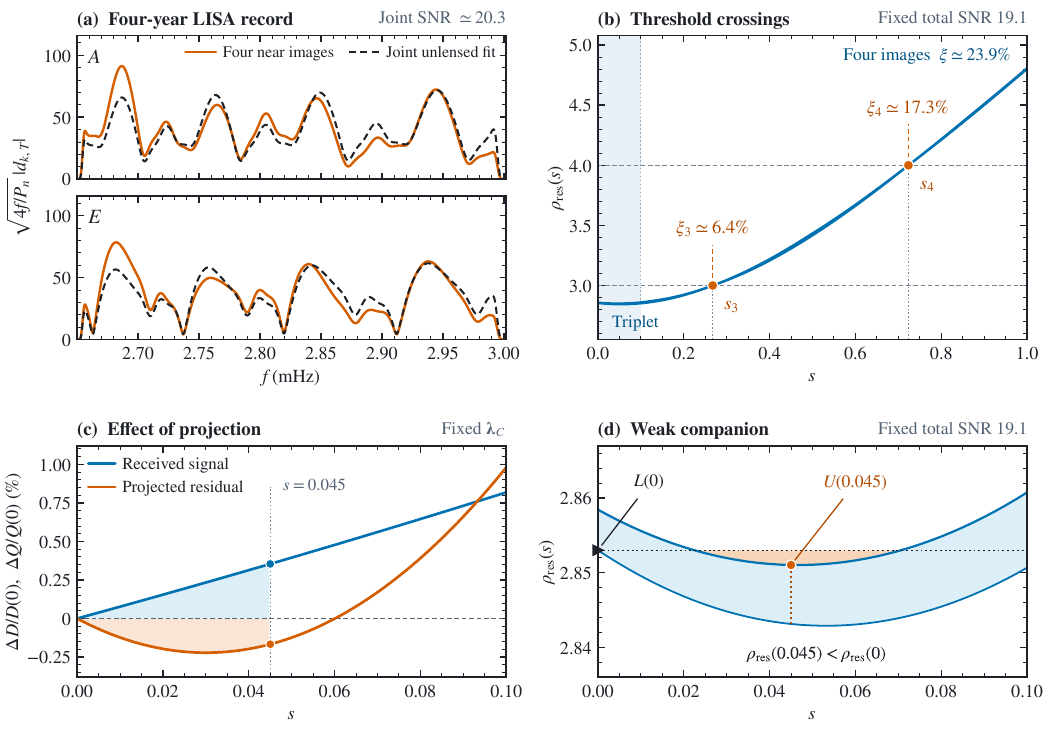}
\caption{Four-year LISA simulation at $\bm{\beta}_C$ with fixed sky
position, the PhenomD quadrupole, and $0.10\le\eta\le1/4$.
(a) Noise-weighted amplitudes $\sqrt{4f/P_n(f)}|d_{k,T}(f)|$ in channels
$k=A,E$ ($P_n=0.3S_n$, Appendix~\ref{app:record_bounds}) for the four near images at their
original strength (solid) and the joint unlensed fit to both complex
records (dashed). (b) At $\rho_C\simeq19.1$, the lower and upper
bounds $L(s)$ and $U(s)$ on $\rres(s)$ nearly coincide.
Percentages give the amplitude ratio
$\xi=s\rho_P/\rho_C$ before coherent addition at the crossings
(orange dots) and at $s=1$.
(c) Percentage changes in received power $D$ and residual power
$Q=Q_{\vlam_C}$ relative to $s=0$, before rescaling. At each $s$ we
refit both complex amplitudes at the fixed triplet parameters $\vlam_C$.
(d) In the shaded interval of (b), the blue band
encloses $\rres(s)$ after full refitting. Orange marks $U(s)<L(0)$.}
\label{fig:mission_fit}
\end{figure*}

At $\bm{\beta}_C$, inside the three-image region but away
from the cusp center, the $500$ s internal delay reduces $|C(f)|$
by nearly half across the band [Fig.~\ref{fig:cluster_interference}(e)].
The triplet residual $\rres(0)\simeq2.85$ at $\rho_C\simeq19.1$ is
below threshold but far larger than the subpercent distortion at
$U=V=0$, consistent with the trend in Eq.~\eqref{eq:narrowband_information_selection}.
Adding the fourth image at its physical strength gives
$\|\vq_{1,0}\|\simeq20.3$. The best joint unlensed fit tracks the
overall $A$ and $E$ spectra but misses successive minima
[Fig.~\ref{fig:mission_fit}(a)], leaving
$\rres[\vq_{1,0}]\simeq5.1$ before rescaling. Varying $\phi$
shifts the fringes without changing the phase span of nearly
three cycles across the band. For each template at fixed $s$,
$Q_{\vlam}-(\zeta/\rho_C)^2D$ depends on $\phi$ through a single sinusoid.

Minimizing over $\phi$ and the template parameters gives
$\rres(1,\phi)>4.02$ for every phase at the triplet SNR,
well above the threshold $\zeta=3$.

\begin{table}[t]
\centering
\caption{Four-year LISA fits near cusp 43 in Abell~2744 with
fixed sky position and the PhenomD quadrupole. The bounds hold over the entire
source region $\mathcal D$. Both four-image rows use the
physical companion amplitude ($s=1$) and allow an arbitrary
constant phase offset $\phi$ at each position. Only the last
row rescales the signal to the local triplet SNR. Detection
requires $\rrec\ge16$ and identification requires
$\rres\ge3$.}
\label{tab:four_year_region}
\renewcommand{\arraystretch}{1.16}
\setlength{\tabcolsep}{2pt}
\begin{tabular*}{\columnwidth}{@{\extracolsep{\fill}}lrrc@{}}
\toprule
Response & $\rrec$ & $\rres$ & Identified\\
\midrule
Triplet & $>17.84$ & $<2.964$ & No\\
Four near images & $>16.64$ & $>3.15$ & Yes\\
Same, equal norm & $>17.03$ & $>3.20$ & Yes\\
\bottomrule
\end{tabular*}
\end{table}

We follow both fields across a small source region $\mathcal D$
of area $2.35\times10^{-11}\,\as^2$ centered on $\bm{\beta}_C$,
whose microarcsecond extent is chosen to certify the polynomial
expansion of the diffraction phase analytically across the full
region. It straddles the $U=-2$ edge of the local window in
Fig.~\ref{fig:cluster_interference}(c). Because the central
bound already allows any relative phase, extending it across
$\mathcal D$ only requires bounding the remaining variations in
spectral shape and amplitude, since any waveform perturbation
shifts the distance to a fixed template family by at most its
norm (Appendix~\ref{app:phase_position}).

As summarized in Table~\ref{tab:four_year_region}, the triplet
alone lifts the binary above the detection threshold everywhere
in $\mathcal D$ yet fails to reveal lensing anywhere in it.
Adding the fourth image exposes lensing across the entire region
without changing the recovery area, giving in Eq.~\eqref{eq:fixedbox_areas}
\[
 \begin{gathered}
  \Omega_{\rm rec}^{C}=\Omega_{\rm rec}^{C+P}=|\mathcal D|,\\[1pt]
  \Omega_{\rm joint}^{C}=0,\qquad\Omega_{\rm joint}^{C+P}=|\mathcal D|,
 \end{gathered}
\]
even when the total SNR at every position is restored to its local
triplet value. The dominance
of the bright merging triplet in signal power is consistent
with recent studies of multiple-image waveforms in elliptical
lenses \cite{Ali2026}, yet here the much fainter fourth image
determines whether lensing can be recognized at fixed SNR. A
template that recovers nearly all the signal power can still
omit the information most relevant to identification. We chose
$\mathcal D$ for its pronounced interference, and the fraction
of the cluster source plane with this property depends on image
configurations elsewhere.

\subsection{Weak companions and critical amplitudes}
\label{sec:record_selection}

To determine how faint the fourth image can be and still reveal
lensing, we hold the two spectral shapes and physical relative
phase ($\phi=0$) fixed at $\bm{\beta}_C$ and vary $s$ from 0
to 1. At the binary parameters and arrival time $\vlam_C$
fitted to the triplet, we find
\[
 \Re(\hC^\dagger\hP)>0,\qquad
 \Re\!\left[(\hC^\perp)^\dagger\hP^\perp\right]<0 .
\]
The parts absorbed by the fit interfere constructively, with a
cross term larger than that in the received signal, leaving
destructive interference between the residuals. For small $s$
this negative cross term in
Eq.~\eqref{eq:record_paired_projection} outweighs the
companion's quadratic residual power, so received power rises
while residual power falls [Fig.~\ref{fig:mission_fit}(c)].
Restoring the triplet SNR lowers the residual further.

This argument holds $\vlam_C$ fixed. To verify that the
drop survives full refitting, a trial fit at $s=0.045$ yields
an upper bound $U(0.045)$ below the lower bound $L(0)$ over the
entire unlensed family at $s=0$ [Fig.~\ref{fig:mission_fit}(d)].
In fact the projected cross term is negative at every optimal
triplet fit, and $\rres(s)$ decreases strictly on $0\le s\le0.02$
(Appendix~\ref{app:record_bounds}).

As the companion strengthens, its own residual power takes over,
lifting $\rres(s)$ to about $4.8$ at $s=1$ while $\rrec$
stays above $18.4$ [Fig.~\ref{fig:mission_fit}(b)]. Since the quadratic coefficient of
$Q_{\vlam}$ never exceeds $\rho_P^2$, the bands in panels (b,d)
enclose $\rres(s)$ even between sampled amplitudes as the best fit
changes (Appendix~\ref{app:record_bounds}).

\begin{figure*}[t]
\centering
\includegraphics[width=\textwidth]{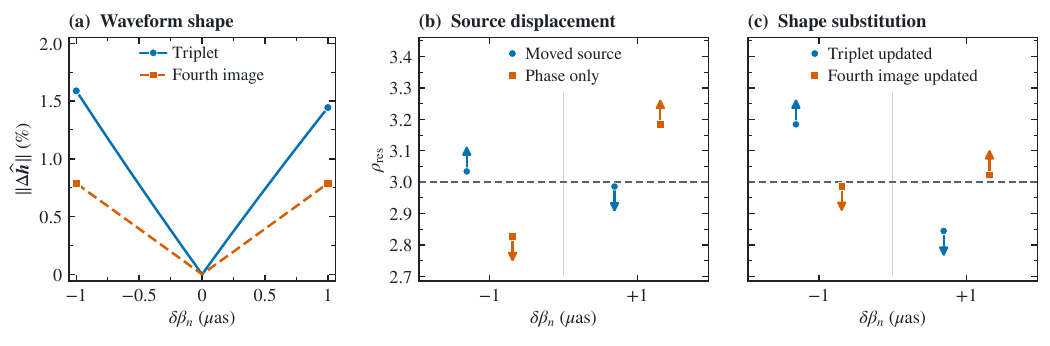}
\caption{Effect of a source displacement $\delta\beta_n$ along the
critical direction $\bm{n}$ from $\bm{\beta}_C$.
(a) For each field, $\|\Delta\widehat{\bm{h}}\|$ is the norm of the
difference between the displaced and central unit records after
aligning their overall phases. The norm is shown as a percentage.
(b) Residual bounds for the displaced source and for a phase
shift alone [Eq.~\eqref{eq:phase_displacement}]. Both waveforms
are scaled to the triplet SNR at the indicated position.
(c) Starting from the phase shift alone, we update the shape
of one field at a time at the same relative phase, now using
the central triplet SNR at both positions. In (b,c) the
amplitude ratio before addition is $\xi=6.55\%$. Markers at
each offset are separated horizontally for clarity. Arrows
point from the one-sided bounds toward the allowed residuals
after refitting. The dashed line marks $\rres=3$.}
\label{fig:source_displacement}
\end{figure*}

Because $\rres(s)$ is nonmonotonic at small $s$ and the best-fitting
binary parameters can shift with $s$, defining a unique critical
companion amplitude requires ruling out multiple crossings of a given
threshold. To test whether each threshold is crossed only once, we
follow the unit vector $\qhat_s$ along a great circle in the real plane
spanned by $\hC$ and $\hP$.
With $\Delta$ the angle between $\qhat_a$ and $\qhat_b$ for
$0\le a<b\le1$, if
\begin{equation}
 \rres^2(b)\ge\rres^2(a)+[\rho_C^2-\rres^2(a)]\sin^2\Delta,
 \label{eq:arc_order}
\end{equation}
every projection onto a template subspace along $a<s\le b$ is
smaller in norm than the best projection at $a$, ensuring
$\rres(s)>\rres(a)$ even when the best-fitting parameters change.

Applying Eq.~\eqref{eq:arc_order} on overlapping arcs and
bounding the endpoints establishes exactly one upward crossing
$\rres(s_\zeta)=\zeta$ on $[0,1]$ for every $2.86\le\zeta\le4.79$
(Appendix~\ref{app:record_bounds}), while leaving open whether
the minimum itself is unique. At $\zeta=3$ we find
$s_3\simeq0.267$, or $\xi_3\simeq6.4\%$. Much of the fringe
pattern survives refitting. Since the triplet residual lies
just below $3$, a companion carrying less than one percent of
the triplet's noise-weighted power can raise it above threshold
despite the initial cancellation. Reaching $\zeta=4$ requires
a much brighter companion [Fig.~\ref{fig:mission_fit}(b)].

Both the initial drop and crossing bounds persist as the lower
$\eta$ cutoff drops from $0.10$ to $0.05$ within the fixed-sky,
aligned-spin quadrupole family. At $\bm{\beta}_C$ and equal
SNR, the endpoints still straddle $\zeta=3$ with higher harmonics
including $(3,2)$ and $(4,2)$ \cite{London2018HM,Kidder2008Modes}
and sky offsets up to $1.5$ arcmin, and the four-image residual
stays above threshold in four simple-precession trials
\cite{Lundgren2014Spin}, though uniqueness is not proved for
these extended families.

\subsection{Source displacement and lensing evidence}
\label{sec:observing_model}

The threshold behavior in Sec.~\ref{sec:record_selection} held the
source position fixed in zero noise. We now examine how classification
responds to small source displacements near threshold and to detector
noise. At full strength the fourth image reveals lensing throughout
$\mathcal D$ at any constant phase offset, whereas a weak
companion is sensitive to phase. At fixed SNR the initial slope of the squared residual for any
optimal triplet template is
\[
 2\Re\!\left\{e^{i\phi}\!\left[(\hC^\perp)^\dagger\hP^\perp
 -\frac{\rres^2(0)}{\rho_C^2}\,\hC^\dagger\hP\right]\right\}.
\]
Shifting $\phi$ by $\pi$ reverses both terms. At $\bm{\beta}_C$ the initial slope
after refitting is negative at $\phi=0$ and positive at
$\phi=\pi$ (Appendix~\ref{app:record_bounds}).

Moving the source changes more than the relative phase.
Up to a phase common to all images, a displacement
$\delta\bm{\beta}$ multiplies the integrand of
Eq.~\eqref{eq:propagation_integral} by
$\exp(-iW\bm{\theta}\cdot\delta\bm{\beta})$.
Its dependence on image position changes the interference
within each pupil, particularly within the bright triplet
[Fig.~\ref{fig:source_displacement}(a)].

Hats denote unit records, and the subscript 0 refers to the
central source. A displacement to
$\bm{\beta}_\pm=\bm{\beta}_C\pm(1\,\mu\mathrm{as})\bm{n}$
changes the relative phase by
\[
 \phi_\beta=\arg\!\left(
 \frac{\widehat{\bm{h}}_{P,0}^\dagger\widehat{\bm{h}}_{P,\beta}}
      {\widehat{\bm{h}}_{C,0}^\dagger\widehat{\bm{h}}_{C,\beta}}\right).
\]
We compare the effect of this phase shift alone with that of
the actual displacement,
\begin{align}
 \vq_{\rm ph}&=\widehat{\bm{h}}_{C,0}+\xi e^{i\phi_\beta}\widehat{\bm{h}}_{P,0},\nonumber\\
 \vq_{\rm pos}&=\widehat{\bm{h}}_{C,\beta}+\xi\widehat{\bm{h}}_{P,\beta},
 \label{eq:phase_displacement}
\end{align}
with $\xi=6.55\%$, normalizing both sums to the local triplet SNR
so that only the spectral shapes differ. At $\bm{\beta}_-$
the phase shift alone falls below threshold while the displaced
source lies above it, and at $\bm{\beta}_+$ the predictions
reverse [Fig.~\ref{fig:source_displacement}(b)]. All four
signals are detectable, and the reversal holds over nonzero
areas around both offsets (Appendix~\ref{app:phase_position}).
Updating one spectral shape at a time at the central triplet
SNR [Fig.~\ref{fig:source_displacement}(c)] shows that updating
only the companion preserves the predictions based on phase alone,
whereas updating the triplet reproduces both displaced
classifications. Because the triplet carries most of the
signal, a small change in its shape can rival the entire
residual of a weak companion.

\begin{figure*}[t]
\centering
\includegraphics[width=\textwidth]{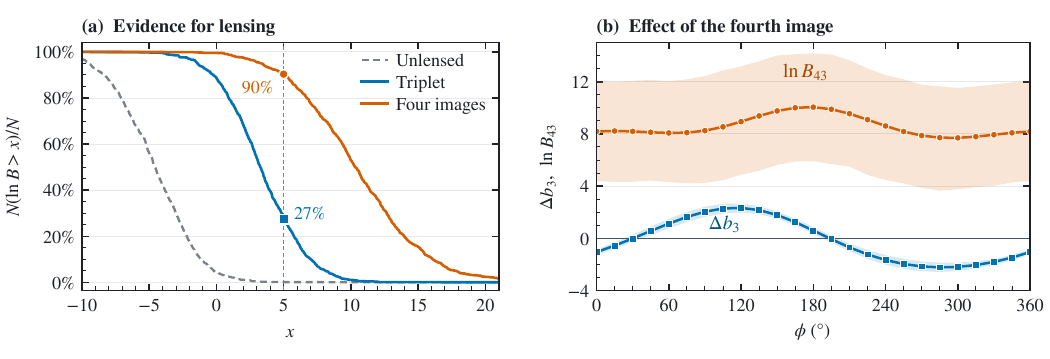}
\caption{Lensing evidence at $\bm{\beta}_C$ in a four-year LISA
simulation at optimal SNR $19.1$. (a) Fraction of $N=1024$ trials
with $\ln B>x$ by injection type. We set $\phi=0$ and
give both lens models equal prior weight. The vertical line marks $x=5$.
(b) Adding the fourth image shifts the log Bayes factor for the
triplet relative to an unlensed binary by $\Delta b_3$ (squares).
At each injected phase offset $\phi$,
$\ln B_{43}$ (circles) compares the two lens models on the same
four-image record. Markers show means and bands span the 16th
to 84th percentiles across 1024 noise realizations.}
\label{fig:lensing_evidence}
\end{figure*}

To test whether the fringes also favor lensing in noisy data,
we compare the Bayesian evidences for lensed and unlensed
models \cite{Mishra2024,LoMagana2023}. At $\bm{\beta}_C$ we pair the
triplet with the four near images at $s=1$, fixing the optimal
SNR at $19.1$ for both signals. Each paired trial shares one Gaussian noise realization
$\bm{n}_{\rm det}$, giving
\[
 \bm{d}_3=\hC+\bm{n}_{\rm det},\qquad
 \bm{d}_4=\rho_C\qhat_{1,\phi}+\bm{n}_{\rm det}.
\]
With evidences $Z_U,Z_3,Z_4$ for an
unlensed binary, the triplet, and the four near images
(Appendix~\ref{app:record_bounds}), equal prior weight on the
two lens models yields $B=(Z_3+Z_4)/(2Z_U)$.

At the physical phase, $27\%$ of the triplet records and $90\%$
of the four-image records exceed $\ln B=5$ across 1024 paired
trials [Fig.~\ref{fig:lensing_evidence}(a)]. These fractions
depend on the models and priors, with no recovered SNR cut or
calibrated false-alarm rate imposed.

Extending earlier studies of omitted-image mismatch \cite{Ali2026},
we ask how omitting the fourth image affects lensing evidence when
all four near images are present [Fig.~\ref{fig:lensing_evidence}(b)].
We first hold the models fixed and change the signal, measuring
the shift in the triplet log Bayes factor $b_3=\ln(Z_3/Z_U)$, and
then hold the four-image record fixed to compare the two lens models
directly,
\[
 \Delta b_3=b_3(\bm{d}_4)-b_3(\bm{d}_3),\qquad
 \ln B_{43}=\ln\frac{Z_4(\bm{d}_4)}{Z_3(\bm{d}_4)}.
\]

At the physical phase the fourth image increases the residual
of the best unlensed fit yet lowers the mean $b_3$. The mean
$\Delta b_3$ becomes positive at $\phi=\pi/2$. At $\phi=\pi/6$
it changes sign between $\bm{\beta}_-$ and $\bm{\beta}_+$ when
we use the local triplet SNR. In both cases the mean
$\ln B_{43}$ at the injected phase stays positive and changes
little.

For a fixed unlensed fit $\bm{h}_{\rm fit}$ to $\hC$, let
$\bm{\delta}=\rho_C\qhat_{1,\phi}-\hC$. Replacing $\bm{d}_3$
by $\bm{d}_4$ shifts the log likelihood ratio of $\hC$ to
$\bm{h}_{\rm fit}$ by $\Re[(\hC-\bm{h}_{\rm fit})^\dagger\bm{\delta}]$
as the common noise cancels. The mean log likelihood ratio of
$\rho_C\qhat_{1,\phi}$ to $\hC$ on $\bm{d}_4$ is
$\|\bm{\delta}\|^2/2$. Varying $\phi$ can reverse the projection
onto the triplet residual with little change in $\|\bm{\delta}\|$.
After marginalization the fringes still favor the four-image
model on average, even when the triplet loses support relative
to an unlensed binary.

\section{Conclusions and discussion}
\label{sec:discussion}

In this work we have followed millihertz gravitational waves
through galaxy clusters, from local cusp diffraction statistics
to four-year LISA waveform fits, to test how far local caustic
theory goes for both signal detection and lensing identification.
We find that crossing the detection threshold and breaking the
waveform degeneracy with unlensed binaries are governed by
different physical mechanisms. While a local caustic description
accurately recovers the aggregate detectable area of bright
merging cores, it cannot by itself determine whether a magnified
signal remains distinguishable after parameter refitting, as a
much fainter external path far outside the core can decide the
outcome. Detecting strongly magnified binaries and identifying
their lensing signatures therefore probe matter on different
scales and in different regions of a galaxy cluster.

On the detection side, universal cusp diffraction extends to
foreground statistics because the same reduced fourth derivative
of the Fermat potential enters both cusp abundance and physical
diffraction widths, so the two must be averaged jointly. More
cusps do not imply a larger detectable area. In a perturbed
fold at fixed tidal variance, smaller scales form denser cusp
networks, whereas smoother scales permit wider coherent
image-plane addition and brighter cores. Raising the detection
threshold therefore selects smoother foreground structure even
as cusp counts drop. Higher-order potential corrections also
separate aggregate accuracy from individual source selection.
In Abell~2744, the quartic approximation closely reproduces
the total recovery area of the selected cusps, yet the symmetric
difference between the selected regions amounts to several
percent of that area. Gains and losses largely cancel within
individual cusps, consistent with the reflection argument.

On the identification side, local caustic theory encounters a
qualitative boundary. Over a narrow inspiral band, short
relative delays among merging images let adjusted unlensed
parameters absorb much of the local amplification. In our
four-year LISA simulation near a cluster cusp, the bright
triplet alone makes the binary detectable across a continuous
source region without exposing lensing, whereas an external
fourth image flips classification across that entire region at
fixed total SNR for any constant phase offset. At the central
source and physical phase, it also raises the fraction of noisy
realizations crossing a fixed Bayesian evidence threshold.
Equally important, because an off-center caustic core already
carries a nonzero unlensed residual, identification is governed
by interference after projection onto the unlensed waveform
manifold rather than by raw image counts or received power.
Constructively interfering received fields can leave
destructively interfering residuals, letting a weak companion
lower the minimum residual initially before lifting it
monotonically across higher thresholds. Near threshold, small
source displacements also alter the bright core enough to
overturn predictions based on phase alone. In noisy data, adding the fourth image can raise or lower the
mean log Bayes factor for the triplet over an unlensed binary,
depending on the relative phase. A local template recovering
nearly all the signal power can therefore still omit the
information most decisive for lensing identification.

These results explain why the high-magnification cross section of
a galaxy cluster cannot be equated with the number of
identifiable gravitational-wave lensing events. That cross
section neither specifies which external images overlap during
an observing window nor captures how much multi-image
interference survives parameter refitting. Clusters with
comparable high-magnification cross sections can therefore
harbor different fractions of unrecognized strongly magnified
events, introducing different systematic biases in inferred
distances, redshifts, source-frame masses, and tests of general
relativity. Our analysis complements recent studies of
overlapping two-image beats \cite{WuLiuLiao2026}, multi-image
templates in elliptical lenses \cite{Ali2026}, and matched
filtering near fold caustics \cite{MoresoSerra2026} by showing
how external paths coupled to a diffractive cusp core govern
the lensing signature surviving refitting.

Looking ahead to space-based missions such as LISA, TianQin, and
Taiji \cite{GutierrezLagos2025,CaliskanOptDepth2023,ShanCluster2026},
our results point to several promising directions for further
study. Extending this analysis to representative samples of
galaxy clusters and binary populations, combined with coherent
multi-image searches and Bayesian model comparisons
\cite{Janquart2023,LoMagana2023}, will quantify how often
external companion images govern lensing classification across
the full source plane and enable more reliable forecasts of
identifiable event rates. On the waveform side, incorporating
higher harmonics, orbital precession, and sky localization
freedom will clarify where intrinsic binary modulations compete
with lensing fringes, providing a broader foundation for
practical searches and parameter inference. In addition, dark
matter subhalos and stellar microlenses
\cite{Diego2019,Mishra2021,Vujeva2026} perturb both local
diffraction widths and the amplitudes and phases of external
images, acting simultaneously on detectability and
identification. Because the bright caustic core and the
surviving interference fringes respond to distinct aspects of
the cluster mass distribution, combining magnified event counts
with waveform structure offers a complementary way to constrain
both cluster matter distributions and small-scale structure.

\smallskip\noindent\textit{Data and code availability.}
We use the published model of Abell~2744 \cite{Bergamini2023}
from \url{https://www.fe.infn.it/astro/lensing/}.
The code and numerical data used in this work are available from the
authors upon request.

\begingroup\rightskip=0pt plus 0.42em\relax
\begin{acknowledgments}
This work was supported by the National Natural Science Foundation of China
under Grants No.~12305063, No.~12547143, and No.~12035005, and by the
National Key Research and Development Program of China under Grant
No.~2020YFC2201400.
\end{acknowledgments}
\endgroup

\appendix

\section{Cusp statistics and recovery areas}
\label{app:fold_statistics}

In the perturbed fold, $g\simeq b-\psi_{xxx}$,
$c\simeq-\psi_{xxy}$, and $H\simeq-\psi_{xxxx}$ to leading
order in $\sigma_{\rm tid}/|r|$. The covariance in
Sec.~\ref{sec:gaussian_recovery} gives independent Gaussian
derivatives with variances $\sigma_g^2=5\sigma_{\rm tid}^2/\ell^2$,
$\sigma_c^2=\sigma_{\rm tid}^2/\ell^2$, and
$\sigma_h^2=35\sigma_{\rm tid}^2/\ell^4$ (for $\psi_{xxxx}$).
The term $-3c^2/r$ couples $H$ to $c$ at next order.
Although $\psi_{xx}$ correlates with $\psi_{xxxx}$, integrating
across the critical band samples its full distribution. Since $\psi_{xx}$ and $g$ are independent, any local weight $Q$
satisfies
\[
 \int\dd x\,p_{\psi_{xx}}(bx)\,\mathbb E[Q\mid\psi_{xx}=bx,g=0]
 =\frac{1}{b}\,\mathbb E[Q\mid g=0].
\]
Taking $Q=|cH|$ with $p_g(0)$ yields $n_c$, and including
$J_\beta\mathcal A_{\rm sel}$ gives the mean area per unit length.

For Fig.~\ref{fig:selection_scales} we take $\sigma_{\rm tid}=0.02$,
$\ell_*=3\,\as$, $r\simeq0.94$, and
$T_0\simeq3.5\times10^6\,\mathrm{s}\,\as^{-2}$ on
$[-2,2]\times[-1,1]$ in $(U,V)$, with cuts
$0.5\le|H|/\sigma_h\le2$ and $|c|/\sigma_c\ge0.5$ to exclude
nearly degenerate cusps. Panels (c,d) use
\[
 \begin{aligned}
 \Phi_5&=\frac{7b}{120\ell^2}u^5
   +\frac{\sqrt5\sigma_{\rm tid}}{6\ell^2}u^3v-\frac b{10}uv^2,\\
 \Phi_6&=-\frac{H}{80\ell^2}u^6-\frac{5c}{24\ell^2}u^4v
         +\frac H{28}u^2v^2+\frac c6v^3 ,
 \end{aligned}
\]
evaluated at $H=\sigma_h$, $c\simeq1.14\sigma_c$ in a symmetric
pupil tapered over $|u|\in[3,5]q_C$ at $f_0=1$ mHz, including the
$v_s(u)$ shift and transverse curvature correction. Here $\Phi_6$
outweighs the positive $\Phi_5$ area correction.

For Abell~2744 we use the 180 components in the published
\href{https://www.fe.infn.it/astro/lensing/A2744_Bergamini23/best.par}{\texttt{best.par}}
file \cite{Bergamini2023}, comprising four cluster halos and
176 galaxy components. We follow the \textsc{Lenstool} convention
for dual pseudoisothermal elliptical mass profiles (dPIE, profile
81) and assume flat $\Lambda$CDM
($H_0=70\,\mathrm{km\,s^{-1}\,Mpc^{-1}}$, $\Omega_m=0.3$).
Relative to $(\mathrm{RA},\mathrm{Dec})=
(3.586244^\circ,-30.400151^\circ)$, cusps 43 and 156 lie at
west and north offsets $(17.2734,10.0138)$ and
$(13.7785,24.5796)$ arcsec. The area comparison uses a pupil tapered over $|u|\in[1.5,2]q_C$
at $1$ mHz with stationary phase in $v$ on the same window
($U\ge-0.375$ at cusp 46 for transverse stability), and refining
the grid from $33^2$ to $257^2$ confirms both areas to the
precision in Sec.~\ref{sec:recovery_stability}.

\section{Waveform fits and critical amplitudes}
\label{app:record_bounds}

\subsection{The two-channel fit}

We take the IMRPhenomD inspiral phase coefficients and amplitudes
from \texttt{WF4Py} \cite{WF4Py,Iacovelli2022Forecast,Iacovelli2022GWFAST}.
Near images and templates are evaluated at the cluster direction
$\bm{N}$ with polarization basis $\bm{e}_1\parallel\bm{e}_z\times\bm{N}$
and $\bm{e}_2=\bm{N}\times\bm{e}_1$, where $\bm{e}_z$ points toward
the north ecliptic pole. We fix the inclination at $\pi/3$, which
gives polarization factors $5/8$ and $i/2$, and set the initial
orbital and constellation phases to zero. Assuming independent noise
in the $A$ and $E$ channels, we set the one-sided noise spectral
density to $P_n=0.3S_n$ in each channel from the low-frequency limit
of the combined response averaged over sky position and polarization
\cite{Robson2019}. After tapering the first and last 30 days of the
four-year record, we project the waveforms onto Legendre polynomials
modulated by the reference phase and whiten the resulting 89 complex
modes per channel, representing the long time series compactly
without losing phase accuracy. For the distant minimum, smoothly
turning on the quadrupole over $0.1$--$0.2$ mHz and cutting at
$100$ mHz leaves no in-band stationary point. Integration by parts,
including finite pupil effects, then bounds its whitened norm below
$10^{-6}$.

Any trial fit gives an upper bound on $\rres$. Our global lower bounds
apply to the unlensed template family defined by the parameter box
in Eq.~\eqref{eq:record_box} or its stated extension. At fixed $\eta$ and
$\chi$, we replace the chirp mass by the phase curvature
$g_2=b_f^2\varphi_0''(f_c)/2$, where $f_c$ and $b_f$ are the band
center and half width, while retaining the full IMRPhenomD phase,
and map $\vlam$ to the dimensionless parameter box
\begin{equation}
 \bm{x}=\left(\frac{\delta g_2}{100},
 \frac{\eta-0.175}{0.075},\frac{\chi}{0.8},
 \frac{\delta\tau}{10^4\,\mathrm{s}}\right)\in[-1,1]^4,
 \label{eq:record_box}
\end{equation}
where $\delta g_2$ and $\delta\tau$ are offsets from the injection.
For the polarization response matrix $\bm{B}(\bm{x})$ on a cell
around $\bm{B}_0$, define
\[
 \delta=\frac{\sup_{\bm{x}}\|\bm{B}(\bm{x})-\bm{B}_0\|_2}
             {\sigma_{\min}(\bm{B}_0)}.
\]
Whenever $\delta<1$, any unit template $\bm{B}_0\bm{a}$ rotates by
at most $\arcsin\delta$ across the cell. A record $\bm{h}$ of norm
$\rho$ at distance at least $\rho_{\rm lo}$ from the reference
subspace therefore obeys
\begin{equation}
 \|\Pi_{\vlam}^\perp\bm{h}\|
 \ge \max\!\left\{0,\,\rho_{\rm lo}\sqrt{1-\delta^2}
 -\delta\sqrt{\rho^2-\rho_{\rm lo}^2}\right\}
 \label{eq:record_angle_bound}
\end{equation}
throughout the cell. We adaptively subdivide Eq.~\eqref{eq:record_box}
and its extension down to $\eta=0.05$. Near minima we tighten the
lower bound along the residual direction with a second-order
expansion and bounded remainder, while trial fits give upper bounds.

For the noisy Bayesian comparison, we assign independent
$\mathcal N(0,\sigma_b^2)$ priors to the four real polarization
amplitudes and integrate the Gaussian likelihood
$\mathcal L\propto e^{-\|\bm{d}-\bm{h}\|^2/2}$ analytically for each
model $\bm{h}$. We then integrate numerically over $\bm{x}$ uniformly
in Eq.~\eqref{eq:record_box} and over $\sigma_b$ log-uniformly on
$[10^{-3},10^3]$, rescaling only the injections to match SNR. Even
when $Z_4$ is marginalized over uniform phase in $[0,2\pi)$, we find
$Z_4>Z_3$ in $\simeq97\%$ of 256 trials at offsets $0$ and $\pi/2$,
and $\ln(Z_4/Z_U)$ at SNR $20.3$ matches nested sampling
\cite{Speagle2020}.

\subsection{Initial decrease and uniqueness of the crossing}

At $\bm{\beta}_C$ and the physical phase $\phi=0$, our analysis of
$\rres(s)$ proceeds in three steps. We first enclose the curve
continuously between sampled amplitudes using concavity, next prove
that $\rres(s)$ decreases strictly near $s=0$, and finally use the
great-circle inequality to establish a single upward crossing
for each threshold in the range $2.86\le\zeta\le4.79$.

Write the numerator and denominator quadratics as
\[
 \begin{aligned}
  Q_{\vlam}(s)&=A_{\vlam}+B_{\vlam}s+C_{\vlam}s^2,\\
  D(s)&=\rho_C^2+2s\Re(\hC^\dagger\hP)+\rho_P^2s^2.
 \end{aligned}
\]
Since $C_{\vlam}=\|\hP^\perp\|^2\le\rho_P^2\simeq20.84$, each function
$Q_{\vlam}(s)-\rho_P^2s^2$ is concave, and hence so is their
pointwise minimum $Q_{\min}(s)-\rho_P^2s^2$. For any $a<s<b$ with
$\omega=(s-a)/(b-a)$, concavity gives
\begin{equation}
 \begin{aligned}
  Q_{\min}(s)&\ge(1-\omega)Q_{\min}(a)+\omega Q_{\min}(b)\\
  &\quad-\rho_P^2(s-a)(b-s).
 \end{aligned}
 \label{eq:continuous_enclosure}
\end{equation}
Global lower bounds give
$\rres(0)>2.853$, $\rres(0.268)>3$, $\rres(0.724)>4$, and
$\rres(1)>4.800$. Combining Eq.~\eqref{eq:continuous_enclosure} with
trial fits produces the narrow bands in Fig.~\ref{fig:mission_fit}(b,d),
with $U(0.045)<2.852$, \mbox{$0.2669<s_3<0.2680$}, and
\mbox{$0.7230<s_4<0.7240$}.

To ensure that the initial drop survives full refitting,
we bound the linear slope $B_{\vlam}$ uniformly over all optimal
triplet templates. Evaluating at $s=a=0.05$ with
opposite phase $\phi=\pi$ corresponds to $Q_{\vlam}(-a)$ and
isolates
\[
 B_{\vlam}=\frac{A_{\vlam}+a^2C_{\vlam}-Q_{\vlam}(-a)}{a}.
\]
Every triplet minimizer obeys $A_{\vlam}<8.171$, while the global
bound at $s=0.05$ and $\phi=\pi$ gives
$\rho_C^2 Q_{\vlam}(-a)/D(-a)>2.875^2$, forcing $B_{\vlam}<-0.24$ at
every minimizer. By compactness of the box, any limit point
as $s\to0^+$ minimizes at $s=0$, so the right derivative of
$\rres^2(s)$ at $s=0$ equals the least slope over all triplet
minimizers, negative at $\phi=0$ (where $D'(0)>0$) and
positive at $\phi=\pi$.

For any $0\le s<s'\le0.02$, let $[\,\cdot\,]_{ss'}$ denote secant
slopes. Combining concavity with $\rres(s)>2.842$ from
Eq.~\eqref{eq:continuous_enclosure} and $D'(0)>27.72$ yields
\[
 \begin{aligned}
  {[Q_{\min}]}_{ss'}&\le -0.24+\rho_P^2(s'+s)<0.594,\\
  \frac{Q_{\min}(s)}{D(s)}[D]_{ss'}&>0.614.
 \end{aligned}
\]
Hence $Q_{\min}/D$ decreases strictly on $[0,0.02]$.

To derive the great-circle condition in Eq.~\eqref{eq:arc_order},
let $\Delta=\angle(\qhat_a,\qhat_b)<\pi/2$ for $a<s<b$. Its sine
follows from the Gram determinant,
\[
 \sin\Delta=(b-a)\frac{\sqrt{\rho_C^2\rho_P^2-[\Re(\hC^\dagger\hP)]^2}}
 {\sqrt{D(a)D(b)}}.
\]
Setting $\alpha=\angle(\qhat_a,\qhat_s)\in(0,\Delta)$, we resolve
$\qhat_s$ with positive weights along $\qhat_a$ and $\qhat_b$.
Subadditivity of $\rrec$ then gives
\begin{equation}
 \rrec[\qhat_s]\le
 \frac{\sin(\Delta-\alpha)\,\rrec[\qhat_a]+\sin\alpha\,\rrec[\qhat_b]}
      {\sin\Delta}.
 \label{eq:arc_interpolation}
\end{equation}
Since $\rres^2(s)=\rho_C^2(1-\rrec^2[\qhat_s])$,
Eq.~\eqref{eq:arc_order} is equivalent to
$\rrec[\qhat_b]\le\rrec[\qhat_a]\cos\Delta$. Substituting this into
Eq.~\eqref{eq:arc_interpolation} yields
$\rrec[\qhat_s]\le\rrec[\qhat_a]\cos\alpha$ and hence
$\rres(s)>\rres(a)$ for all $a<s\le b$.

To verify Eq.~\eqref{eq:arc_order} continuously across an interval
at fixed $b$, we bound its right-hand side from above using a trial
fit $Q_{\vlam}(a)$ and a positive tangent line
$D_{\rm tan}(a)\le D(a)$. Since $D(a)\ge\rho_C^2$, that upper bound takes the form
\[
 \rho_C^2\!\left[\frac{Q_{\vlam}(a)}{D_{\rm tan}(a)}
 +\frac{\rho_P^2(b-a)^2}{D(b)}\right].
\]
Because $Q_{\vlam}(a)\ge0$ for all real $a$, the ratio
$Q_{\vlam}(a)/D_{\rm tan}(a)$ is convex wherever $D_{\rm tan}(a)>0$,
so checking the interval endpoints certifies Eq.~\eqref{eq:arc_order}
throughout the interval. With the tangent at $s=0$, the triplet fit
keeps $\rres(s)<2.86$ for $s\le0.07$ and satisfies
Eq.~\eqref{eq:arc_order} on $[0.07,0.12]$ with $b=0.268$ and on
$[0.12,0.75]$ with $b=1$. Switching to the four-image fit and the
tangent at $s=1$ extends the $b=1$ bound to $0.995$, ruling out
recrossing. For any crossing above $0.995$, the right-hand side at
$b=1$ is at most $\zeta^2+\rho_P^2(0.005)^2<4.80^2<\rres^2(1)$ for
all $\zeta\le4.79$. Together these bounds leave a single upward
crossing on $[0,1]$ for every $2.86\le\zeta\le4.79$.

\section{Relative phase and finite source regions}
\label{app:phase_position}

To establish that the four-image identification in
Table~\ref{tab:four_year_region} holds for any constant phase offset
$\phi$, we first eliminate $\phi$ analytically at the central source
$\bm{\beta}_C$ for each fixed template $\vlam$. Set $Y=(\hC,\hP)$ and define the $2\times2$ matrix
\[
 M^{(\zeta)}=Y^\dagger\!\left[\Pi_{\vlam}^\perp
 -\left(\frac{\zeta}{\rho_C}\right)^2 I\right]Y.
\]
Since $\phi$ enters the margin $Q_{\vlam}-(\zeta/\rho_C)^2D$ as a
single sinusoid, minimizing over $\phi$ gives
\begin{equation}
 \min_\phi\!\left[Q_{\vlam}-\left(\frac{\zeta}{\rho_C}\right)^2 D\right]
 =M_{00}^{(\zeta)}+s^2M_{11}^{(\zeta)}-2s|M_{01}^{(\zeta)}|.
 \label{eq:all_phase_margin}
\end{equation}
In cells where the angle bound of Eq.~\eqref{eq:record_angle_bound}
does not already certify positivity, we evaluate the minimum over 16
equally spaced phases at the cell center. That discrete minimum
exceeds Eq.~\eqref{eq:all_phase_margin} by at most
$2s|M_{01}^{(\zeta)}|[1-\cos(\pi/16)]$, while moving across the cell
changes the off-diagonal entry by at most
$|\Delta M_{01}^{(\zeta)}|\le\delta\rho_C\rho_P$. At $\bm{\beta}_C$, positivity of Eq.~\eqref{eq:all_phase_margin}
across the template box at $s=1$ and $\zeta=4.02$ proves
$\rres(1,\phi)>4.02$ for all $\phi$, while a trial fit gives
$\rres(1,\phi)<5.8$.

Because the central bound already covers arbitrary constant phase
offsets, extending it across the continuous source region $\mathcal D$
requires only bounding the remaining variations in spectral shape
and relative amplitude. The region $\mathcal D$ is defined by
$|\delta\beta_n+0.01\delta\beta_m|\le1\,\mu\mathrm{as}$ and
$|\delta\beta_m|\le5.87\,\mu\mathrm{as}$. Up to a common phase,
pupil phase shifts across $\mathcal D$ stay below $0.61$ rad, so a
12th-order polynomial expansion leaves a remainder below
$0.61^{13}/13!$. Decomposing the displaced records as
\[
 \bm{h}_{C,\beta}=A_\beta\bm{h}_{C,0}+\bm{e}_C,\quad
 \bm{h}_{P,\beta}=B_\beta\bm{h}_{P,0}+\bm{e}_P,
\]
and absorbing the relative phase $\arg(B_\beta/A_\beta)$ into $\phi$
bounds the norm difference from a scaled central record at $s=1$ by
\begin{equation}
 e_{\mathcal D}=\|\bm{e}_C\|+\|\bm{e}_P\|+
 \big||B_\beta|-|A_\beta|\big|\,\|\bm{h}_{P,0}\|.
 \label{eq:source_shape_transfer}
\end{equation}
Including a $5\times10^{-4}$ numerical error allowance per record at
fixed lens interpolation, with actual quadrature error at most
$1.1\times10^{-4}$ and excluding lens mass-model uncertainties,
yields $e_{\mathcal D}<0.605$ and a scaled central signal norm
$\|A_\beta(\bm{h}_{C,0}+e^{i\phi}\bm{h}_{P,0})\|\ge\rho_{\mathcal D}\simeq17.87$.
By the triangle inequality, the unscaled residual obeys
\[
 \rres[\vq_{1,\phi}]\ge 4.02\,\frac{\rho_{\mathcal D}}{\rho_{C,0}}
 -e_{\mathcal D},
\]
where $\rho_{C,0}$ is the central triplet norm. Because the
perturbation rotates the signal by at most
$\arcsin(e_{\mathcal D}/\rho_{\mathcal D})$, rescaling to the local
triplet norm $\rho_{C,\beta}$ gives
\begin{equation}
 \rres(1,\phi)\ge\rho_{C,\beta}
 \sin\!\left[\arcsin\frac{4.02}{\rho_{C,0}}
 -\arcsin\frac{e_{\mathcal D}}{\rho_{\mathcal D}}\right].
 \label{eq:phase_local_bound}
\end{equation}
Similarly, $\cos[\arcsin(5.8/\rho_{C,0})+\arcsin(e_{\mathcal D}/\rho_{\mathcal D})]$
bounds the recovered fraction from below, and a common trial fit
bounds the unscaled recovered SNR, giving
Table~\ref{tab:four_year_region}.

Finally, to separate triplet and companion shape changes in the
source-displacement reversal of Fig.~\ref{fig:source_displacement},
we align each displaced unit record in phase with the central record
and write $\vq_{\rm pos}\propto\widetilde{\bm{h}}_{C,\beta}+
\xi e^{i\phi_\beta}\widetilde{\bm{h}}_{P,\beta}$. Updating only $\hP$ rotates $\vq_{\rm ph}$ by at most
\[
 \arcsin\!\left(\frac{\xi\,\|\widetilde{\bm{h}}_{P,\beta}-\widehat{\bm{h}}_{P,0}\|}{1-\xi}\right),
\]
shifting $\rres$ by $<0.012$ at $\rho_{C,0}$ and leaving the
phase-only classification unchanged. To isolate shape changes,
Fig.~\ref{fig:source_displacement}(c) normalizes both offsets to
$\rho_{C,0}$. At $\bm{\beta}_-$, this rescaling alone lifts the
triplet residual above threshold.
For unit records with overlap $\gamma$ and error
$\epsilon_{\rm err}<|\gamma|$, the relative phase shifts by at most
$\arcsin(\epsilon_{\rm err}/|\gamma|)$, preserving the
Fig.~\ref{fig:source_displacement}(b) reversal for
$6.53\%\le\xi\le6.57\%$ on strips around $\bm{\beta}_\pm$.

\bibliography{BF-DBH}

\end{document}